\documentclass[11pt]{article}
\usepackage[T1]{fontenc}
\usepackage[utf8]{inputenc}
\usepackage{lmodern,microtype}
\usepackage[margin=1in]{geometry}
\usepackage{amsmath,amssymb,amsthm,mathtools}
\usepackage{enumitem,booktabs,array,needspace,placeins}
\usepackage[dvipsnames]{xcolor}
\usepackage[colorlinks=true,linkcolor=MidnightBlue,citecolor=MidnightBlue,urlcolor=MidnightBlue]{hyperref}
\usepackage{aliascnt}
\usepackage{authblk}
\usepackage[nameinlink,noabbrev,capitalise]{cleveref}
\usepackage{fancyhdr}
\setlist{nosep,leftmargin=1.8em}
\allowdisplaybreaks[1]
\newtheorem{theorem}{Theorem}[section]

\newaliascnt{proposition}{theorem}
\newtheorem{proposition}[proposition]{Proposition}
\aliascntresetthe{proposition}

\newaliascnt{lemma}{theorem}
\newtheorem{lemma}[lemma]{Lemma}
\aliascntresetthe{lemma}

\newaliascnt{corollary}{theorem}
\newtheorem{corollary}[corollary]{Corollary}
\aliascntresetthe{corollary}

\theoremstyle{definition}

\crefname{algorithm}{Algorithm}{Algorithms}

\newaliascnt{definition}{theorem}

\aliascntresetthe{definition}

\newaliascnt{assumption}{theorem}

\aliascntresetthe{assumption}

\theoremstyle{remark}
\newaliascnt{remark}{theorem}
\newtheorem{remark}[remark]{Remark}
\aliascntresetthe{remark}
\usepackage{thm-restate}

\DeclareMathOperator{\conv}{conv}
\DeclareMathOperator{\relint}{relint}
\DeclareMathOperator{\range}{range}
\DeclareMathOperator{\diag}{diag}
\DeclareMathOperator{\Cov}{Cov}
\DeclareMathOperator{\Var}{Var}
\DeclareMathOperator{\tr}{tr}
\DeclareMathOperator{\OPT}{OPT}

\newcommand{\R}{\mathbb R}\newcommand{\E}{\mathbb E}
\newcommand{\one}{\mathbf1}\newcommand{\cB}{\mathcal B}
\newcommand{\cR}{\mathcal R}

\newcommand{\norm}[1]{\lVert#1\rVert}
\newcommand{\KL}{D_{\mathrm{KL}}}

\newcommand{\hh}{\mathsf H}
\newcommand{\M}{\mathcal M}

\newcommand{\N}{\mathcal N}
\newcommand{\C}{\mathbb C}

\crefname{assumption}{Assumption}{Assumptions}
\hypersetup{}
\let\originalthebibliography\thebibliography
\renewcommand{\thebibliography}[1]{\originalthebibliography{#1}\setlength{\itemsep}{2pt}\setlength{\parskip}{0pt}}

\title{Iterative Rounding for Determinant Maximization and Real Stable Polynomials}

\author{Nikhil Bansal\thanks{University of Michigan. Email: \texttt{bansaln@umich.edu}. Supported by NSF award CCF-2504995.}  \quad
Wenzheng Li
\thanks{University of Bonn, Germany, \texttt{li.wenzheng.14@gmail.com}} \quad
Mohit Singh
\thanks{Georgia Tech, \texttt{mohit.singh@isye.gatech.edu} }\quad
Yuze Xu \thanks{University of Michigan. Email: \texttt{yuzex@umich.edu}}}

\date{}
\begin{document}
\maketitle

\begin{abstract}
In the matroid-constrained determinant maximization problem, we are given vectors $v_{1},\dots,v_{n} \in \mathbb{R}^{d}$ and a matroid $\mathcal{M}$ on $[n]$ of rank $r \ge d$, and the goal is to find a basis $B$ of $\mathcal{M}$ maximizing $\det(\sum_{i \in B} v_{i}v_{i}^{\top})$. We give a deterministic polynomial-time $e^{O(d)}$-approximation algorithm for this problem, resolving the long-standing gap between estimation and approximation algorithms for general matroids and matching the known APX-hardness up to a constant in the exponent.
Moreover, our approach is elementary and bypasses the non-constructive capacity bounds in previous works. We introduce a new, self-reducible convex relaxation and round it gradually to an integral basis guided by an entropic regularizer.

\medskip

More generally, our framework yields a deterministic $e^{O(d)}$-approximation algorithm for maximizing any homogeneous multiaffine real stable polynomial of degree $d$ with nonnegative coefficients over the bases of an arbitrary matroid of rank $r \ge d$ (given a value oracle, or a randomized algorithm given a weaker coefficient oracle). Finally, as a step beyond real stable polynomials toward completely log-concave polynomials, we also obtain a deterministic $e^{O(d)}$-approximation for maximizing weighted matroid basis-generating polynomials.

\end{abstract}

\vspace{1cm}

\thispagestyle{empty}
\newpage
\setcounter{page}{1}
\allowdisplaybreaks
\pagenumbering{arabic}
\section{Introduction}\label{sec:intro}

In the matroid-constrained determinant maximization problem, we are given vectors $v_{1},\dots,v_{n} \in \mathbb{R}^{d}$ and a matroid $\mathcal{M}$ on $[n]$ with family of bases $\mathcal{B}(\mathcal{M})$, and we wish to find a base $B \in \mathcal{B}(\mathcal{M})$ that maximizes $\det ( \sum_{i \in B} v_{i} v_{i}^{\top})$.

Here $r$, the rank of $\mathcal{M}$, specifies the number of vectors selected, while the ambient dimension $d$ determines the degree of the determinant; we focus on the regime $r \ge d$ (as the case $r < d$ reduces to $r = d$ by elementary symmetric polynomial extensions). This framework  models a wide range of problems across statistics (as the D-optimal design problem \cite{Puk06, MSTX19, SX20}), machine learning and determinantal point processes \cite{KT12, ESV17}, fair allocation and Nash social welfare \cite{MNST20, BLPS25}, and convex geometry \cite{Kha95, Pac04, Nik15}.

The uniform matroid case (any $d$ vectors are feasible) was first studied by Khachiyan \cite{Kha95}, who gave a $d^{O(d)}$-approximation. In substantial progress, Nikolov \cite{Nik15} improved this to $e^{d + o(d)}$, matching the known $e^{\Omega(d)}$-inapproximability  \cite{CM13, DSEFM15} up to the base of the exponent\footnote{For $r > d$, the problem also becomes hard for combinatorial reasons, beyond just geometric volume. For example, it captures Nash social welfare and remains $c^{d}$-hard to approximate even for axis-aligned vectors~\cite{lee2017apx}.}. Nikolov and Singh \cite{NS16} introduced a geometric convex program, and showed using Gurvits' capacity inequalities~\cite{Gur08} for real stable polynomials \cite{BBL09, Wag11} that it {\em estimates} the optimum within a factor of $e^{d}$ for partition matroids.

Through a series of works generalizing the capacity inequalities to stable-polynomial inequalities \cite{AG17, SV17} and the theory of completely log-concave (Lorentzian) polynomials \cite{ALOV19, BH20, AOV21}, this estimation guarantee was extended to all matroids, culminating in an $e^{O(d)}$-estimation bound for general matroid constraints~\cite{MNST20,AOV21}.

\medskip
\noindent {\bf Estimation vs.\ algorithms.}
Despite the impressive progress on the estimation side, designing efficient approximation algorithms that actually output a base $B$ with $e^{O(d)}$ guarantee has proved much harder.
A key obstacle is that the estimation results
bound the
integrality gap of a convex program
using
Gurvits' capacity inequalities for stable and strongly log-concave polynomials \cite{Gur08, AG17, AOV21}, which by themselves are non-algorithmic.
So all algorithmic approaches have relied on other methods, giving weaker results.

Ebrahimi, Straszak, and Vishnoi \cite{ESV17} gave an $e^{O(n)}$-approximation for partition and regular matroids via anti-concentration (which yields $e^{O(d)}$ for support size $O(d)$). Madan et al.~\cite{MNST20} developed sparsification techniques to obtain an $e^{O(d^{2})}$-approximation for general matroids. More recently, Brown et al.\ \cite{BLP22, BLPS22} introduced matroid-intersection algorithms based on local exchange methods to obtain a $d^{O(d)}$-approximation for general matroids. However, they also showed that these methods cannot improve the approximation factor below $d^{\Omega(d)}$.

Very recently, $e^{O(d)}$-approximation algorithms were obtained for the case of partition matroids by Bansal and Xu \cite{BX26} and, independently, by Sun and Vondr\'{a}k \cite{SV26}. However, both approaches rely crucially on the structure of partition matroids and hit fundamental bottlenecks on general matroids.  Specifically,

\smallskip

(i) \cite{SV26} refines the approach of \cite{ESV17} by using $1/2$-stable random variables to aggregate vectors within each part of the partition matroid into a single vector and round one part at a time.
But no such analogue exists for general matroids.

\smallskip

(ii) \cite{BX26} sparsifies the fractional support to size $O(d)$ and then invokes \cite{ESV17}
as a terminal rounding step.
However, even if one could sparsify the solution to $O(d)$ variables for general matroids, the algorithm would be stuck, as no $e^{O(d)}$ terminal rounding is known for general matroids.

\medskip

Thus, whether an $e^{O(d)}$-approximation is achievable for general matroids has remained a major open question.

\subsection{Our Results}

We resolve this question and close the gap between estimation and approximation for determinant maximization for general matroids, up to constant factors in the exponent. In fact, we establish our results in the broader framework of real stable polynomial maximization. In this problem, we are given a homogeneous multilinear real stable polynomial of degree $d$ (see Section~\ref{sec:continuous} for definitions) and a matroid $\mathcal{M}$ on $[n]$ of rank $r \ge d$ and our goal is to find a base $B$ of $\M$ maximizing $p(\one_B)$.
Our main result is an $e^{O(d)}$-approximation algorithm for this general polynomial optimization problem.

\begin{theorem}[Real stable polynomial maximization]
\label{thm:main-stable}
Let $p(z_{1},\dots,z_{n})$ be a homogeneous multiaffine real stable polynomial of degree $d$,
and let $\mathcal{M}$ be a matroid on $[n]$ of rank $r \ge d$ given by an independence oracle. For any $\epsilon > 0$, there is a polynomial-time algorithm that returns a base $B \in \mathcal{B}(\mathcal{M})$ such that
\[
    \log p(1_{B}) \ge \max_{B^{*} \in \mathcal{B}(\mathcal{M})} \log p(1_{B^{*}}) - 14d - \epsilon.
\]
The algorithm is deterministic given a value oracle for $p$, and succeeds with high probability given a coefficient oracle for $p$ and an independence oracle for its support matroid $\mathcal{N}$.\footnote{
For such polynomials $p(z) = \sum_{S \subseteq [n],\, |S| = d} c_{S} z^{S}$ where $z^{S} = \prod_{i \in S} z_{i}$, all coefficients have the same sign (so we can assume they are non-negative), and the sets $\{S: c_S>0\}$ in the support form the bases of a matroid \cite{BBL09}.
}
\end{theorem}

Since the polynomial $p(z) = \det ( \sum_{i=1}^{n} z_{i} v_{i} v_{i}^{\top})$ is known to be real stable (see survey by \cite{Wag11}), so the theorem specializes to the matroid-constrained determinant maximization.
Moreover, as $p(z)$ can be evaluated exactly in polynomial time, Theorem~\ref{thm:main-stable} immediately gives the following.

\begin{corollary}[Determinant maximization]
\label{cor:det-max}
There is a deterministic polynomial-time algorithm that, given vectors $v_{1},\dots,v_{n} \in \mathbb{R}^{d}$, a matroid $\mathcal{M}$ on $[n]$ of rank $r \ge d$, and $\epsilon > 0$, returns a base $B \in \mathcal{B}(\mathcal{M})$ such that
\[
    \log \det \Bigl( \sum_{i \in B} v_{i} v_{i}^{\top} \Bigr) \ge \max_{B^{*} \in \mathcal{B}(\mathcal{M})} \log \det \Bigl( \sum_{i \in B^{*}} v_{i} v_{i}^{\top} \Bigr) - 14d - \epsilon.
\]
\end{corollary}

\medskip
\noindent {\bf Our Approach.}
Interestingly, in addition to being algorithmic, our techniques are also completely elementary and self-contained, and do not use much beyond standard linear algebra and optimization.
In particular, we do not rely on Gurvits' capacity
inequalities for stable and strongly log-concave polynomials.\footnote{Even previous algorithmic approaches
\cite{MNST20, BX26} relied on these to certify that a sparsified
support still contains a good integral basis.}
Despite much interest, prior to our work, it was unclear how to prove $e^{O(d)}$ estimation bounds for determinant maximization, beyond special cases, without appealing to the theory of real stable polynomials.

Our result is based on two main ideas. First, we give a new, convex relaxation for the problem, which has a crucial \emph{self-reducible} property
---fixing a coordinate with $x_{i} = 1$ keeps the residual problem feasible.
This property was lacking in the previous relaxations
\cite{NS16, AG17, MNST20},
which ruled out several natural rounding approaches.
Second, we give a new \emph{iterative rounding} algorithm guided by an entropic regularizer, inspired by techniques in constructive discrepancy theory and pipage rounding \cite{AS04, Ban10, CCPV11, BX26}.

We refer to Section \ref{sec:overview} for a more technical overview.

\medskip
\noindent{\bf  Beyond real stable polynomials.}
A natural question is whether an $e^{O(d)}$-approximation holds more generally for any completely log-concave (CLC) polynomial \cite{AGV18, BH20}. As a step in this direction, we consider the canonical family of CLC polynomials that are \emph{not} real stable: the weighted matroid basis-generating polynomials
\[
    p_{\mathcal{N}, w}(z) = \sum_{S \in \mathcal{B}(\mathcal{N})} w^{S} z^{S}
\]
of an arbitrary matroid $\mathcal{N}$ of rank $d$ with element weights $w \in \mathbb{R}_{>0}^{n}$.  We obtain the following algorithmic result.

\begin{theorem}[Matroid basis-polynomial maximization]
\label{thm:matroid-basis}
There is a deterministic polynomial-time algorithm that, given a matroid $\mathcal{N}$ on $[n]$ of rank $d$, a matroid $\mathcal{M}$ on $[n]$ of rank $r \ge d$, weights $w \in \mathbb{R}_{>0}^{n}$, and $\epsilon > 0$, returns a base $B \in \mathcal{B}(\mathcal{M})$ such that
\[
    \log p_{\mathcal{N}, w}(1_{B}) \ge \max_{B^{*} \in \mathcal{B}(\mathcal{M})} \log p_{\mathcal{N}, w}(1_{B^{*}}) - 15d - \epsilon.
\]
\end{theorem}

\begin{remark}\label{rem:counting}
Very recently, Chen and Liu~\cite{CL26} and OpenAI~\cite{OpenAI26matroid} announced a fully polynomial randomized approximation scheme (FPRAS) for counting the common bases of two matroids. More generally, \cite{CL26} gives an FPRAS for estimating $\sum_{B\in\cB(\M)}q_B$, the inner product of any multiaffine CLC polynomial $q(z)=\sum_{S}q_Sz^{S}$ with the basis generating polynomial of a matroid $\M$. Together with the estimation methods discussed above, this gives a randomized $e^{2d+o(d)}$-approximation for maximizing any homogeneous multiaffine CLC polynomial $p$ of degree $d$, given by a value oracle, under a matroid constraint, via the method of conditional expectations as was used for Nash social welfare in~\cite{AOSS17}. More precisely, Gurvits' capacity inequalities~\cite{Gur08} and their extensions~\cite{AG17, SV17, AOV21} give a distribution over the bases of $\M$ such that a random base $B$ drawn from it satisfies $\E[p(\one_B)]\ge e^{-2d-o(d)}\max_{B^*\in\cB(\M)}p(\one_{B^*})$. One can then fix the elements of $B$ one at a time, using the FPRAS to estimate the conditional expectations.
\end{remark}

In contrast, given a value oracle for $p$, our algorithm is deterministic. It applies iterative rounding directly to a new convex program, and uses neither capacity inequalities nor Markov chain sampling. The approximation ratio $e^{2d+o(d)}$ above is better than ours, and it is not clear whether our iterative rounding framework can match it. Moreover, our current analysis applies only to real stable polynomials and matroid basis polynomials. However, we believe that our approach for real stable polynomials, used in \cref{thm:main-stable}, gives a similar guarantee for general CLC polynomials. We briefly discuss this in \cref{sec:clc-discussion}.

\subsection{Roadmap and Technical Overview}\label{sec:overview}

The rest of the paper is organized as follows.
To explain the ideas as clearly as possible, we present the proof of Theorem \ref{thm:main-stable} in three steps.
In Section \ref{sec:rank-d}, we consider the special case of determinant maximization for general matroids with rank $r = d$. Moreover, we describe the analysis using an idealized continuous process (without running time considerations).
This already allows us to explain the key new ideas: the stronger relaxation and the regularizer based rounding, while keeping the technicalities to a minimum.

In Section \ref{sec:continuous}, we extend our relaxation to rank $r \ge d$ and general real stable polynomials, but still consider a continuous rounding process. In Section \ref{sec:finite}, we describe the polynomial-time algorithm, obtained by discretizing the continuous rounding.
In Section \ref{sec:extensions}, we describe our result for matroid basis polynomials and discuss the case of general CLC  polynomials.

In this overview, we mostly focus on determinant maximization for $r = d$, and describe the two main ingredients.

\paragraph{A self-reducible convex relaxation.}
Let $P(\mathcal{M})$ be the base polytope of $\mathcal{M}$.
We give a new relaxation of the form $\max_{x\in P(\M)} f(x)$, where $f$ is concave and $f(\one_B)=\log\det(\sum_{i\in B}v_iv_i^\top)$ for every basis $B$ of $\M$.

The relaxation builds on previous works~\cite{NS16,AG17,MNST20} but differs in two important ways. It is pointwise tighter, and it is \emph{self-reducible}: if a variable is set to $0$ or $1$, we can fix it and solve the residual problem without a loss in the objective. Recall that this was a major challenge in previous approaches. This feature allows us to apply an iterative algorithm that we explain next.

\paragraph{Iterative rounding using regularized entropy.} We consider a regularized objective $\Psi(x)=f(x)-g(x)$, where $g$ is a suitably chosen function
 that satisfies two crucial properties:

\smallskip

 (i) (Boundedness.) $0\leq g(x)\leq  O(d)$ for each feasible $x$.

 (ii) (Improving direction.) At every fractional $x$, there exists a direction $v$ such that $x+tv$ and $x-tv$ are both feasible for small enough $t>0$ and
    \[ \tfrac{1}{2} (\Psi(x+tv)+\Psi(x-tv))> \Psi(x)\]
Given these properties, the rounding algorithm is now simple. We solve the relaxation to obtain an optimal fractional solution $x^0$, and then increase $\Psi$ until we reach an integral solution $x^*=\one_B$ for some basis $B$ of $\M$ that is guaranteed by property (ii). Whenever a variable reaches $0$ or $1$, we fix it and continue on a lower-dimensional face, so the process ends at an integral point. The approximation guarantee follows as:
\[
 \log\det\Bigl(\sum_{i\in B}v_iv_i^\top\Bigr)=f(\one_B)\ge\Psi(\one_B)\ge\Psi(x^0)\ge f(x^0)-\alpha d\ge\log\OPT-\alpha d,
\]
where the first and third inequalities use boundedness of $g$ and the second uses that $\Psi$ only increases.

The heart of the analysis is designing $g(x)$ to dominate the negative curvature of $f(x)$. Understanding the Hessian $\nabla^{2} f(x)$ is a key step,
and roughly speaking, it turns out that $\nabla^{2} f(x)$ blows up like $1/x_{i}$ or $1/(1-x_{i})$ near 0/1. This suggests using binary entropy
(which has Hessian $-1/x_i \,-1/(1-x_i)$)
as a regularizer to dominate it.
 Unfortunately, binary entropy can be as large as $d\log(n/d)$, violating boundedness when $n$ is large.
To get around this, we use a more complicated function $g$, which is a minimum of two entropy-like functions. We discuss the details formally in the next section, focusing on determinant maximization for $r=d$.

\section{Determinant Maximization: rank $r=d$}\label{sec:rank-d}

We consider the case of determinant maximization when the constraint matroid
$\M$ has rank $r=d$. Given vectors $v_1,\ldots,v_n\in\R^d$, write
\[
 p(z)=\det\Bigl(\sum_i z_i v_i v_i^\top\Bigr)
     =\sum_{|S|=d}c_Sz^S, \qquad \text{ where }
 c_S=\det\Bigl(\sum_{i\in S}v_i v_i^\top\Bigr).
\]
As $r=d$, our goal is to find a basis $B$ of $\M$ maximizing $p(\one_B)=c_B = \det\left(\sum_{i\in B} v_i v_i^\top\right)$.
We begin by defining a convex relaxation for the problem, and discuss its various properties.

\subsection{The convex relaxation}
Let $P(\M) = \conv\{\one_B : B \in \cB(\M)\}$ be the base polytope of $\M$. For  any $\theta \in \R^n$ and set $S \subset [n]$, let us denote $\theta(S) = \sum_{i\in S}\theta_i$. Our convex relaxation builds on the formulation used in previous works~\cite{NS16,AG17,MNST20}, but differs in important ways that we outline below.

\begin{equation}\label{eq:concave_program_r=d_det}
 \mathrm{REL} = \max_{x\in P(\M)}f(x), \qquad
 f(x) =\inf_{\theta\in\R^n:\,x^\top \theta\ge 0} \log\det\Bigl(\sum_{i=1}^n x_i e^{\theta_i} v_i v_i^\top\Bigr)
\end{equation}
The fact that the program above is a relaxation follows immediately. Pick any $x=\one_B$ for any basis $B$ of $\M$. Then using multi-linearity of the determinant, and $|B|=d$, we have

      \[
f(\one_B)=\inf\limits_{\substack{\theta\in\mathbb R^n\\ \theta(B) \ge0}}\log\det\Bigl(\sum_{i\in B}e^{\theta_i}v_iv_i^\top\Bigr)=\inf\limits_{\substack{\theta\in\mathbb R^n\\ \theta(B)\ge0}}\Bigl\{\sum_{i\in B}\theta_i+\log\det\Bigl(\sum_{i\in B}v_iv_i^\top\Bigr)\Bigr\}=\log\det\Bigl(\sum_{i\in B}v_iv_i^\top\Bigr).
\]

Now we discuss the solvability of the program and show concavity of $f(x)$ by giving an equivalent reformulation, which removes the condition $x^\top \theta=0$.

\begin{lemma}\label{lem:rank-d-convex-concave}
 We have
\begin{equation} \label{eq:def_f_reformulation}
f(x)=\inf_{\theta\in\R^n}\left\{\log \det\left(\sum_{i=1}^n e^{\theta_i} v_i v_i^\top \right) -\theta\cdot x\right\}
 +\sum_ix_i\log x_i.
\end{equation}
Additionally, the inner minimization over $\theta$ is a convex problem and $f$ is a concave function of $x$. Thus, there is a polynomial time algorithm that solves $\max_{x\in P(\M)} f(x)$.
\end{lemma}
\begin{proof}
 Observe that $p(x\circ e^{\theta})= \det\Bigl(\sum_{i=1}^n x_i e^{\theta_i} v_i v_i^\top\Bigr)$ and $f(x)=\min_{\theta:\theta^\top x\geq 0}  \log p(x\circ e^\theta)$. Let $x\in P(\M)$, so $x\ge0$ and $\sum_ix_i=d$. Since $p$ is
homogeneous of degree $d$, replacing $\theta$ by
$\theta-\frac{\theta\cdot x}{d}\one$ lowers $\log p(x\circ e^\theta)$ by
$\theta\cdot x$ and makes $\theta\cdot x=0$. Hence the constraint
$\theta\cdot x\ge0$ in \eqref{eq:concave_program_r=d_det} can be
replaced by a penalty: if $\theta\cdot x\ge0$, then
$\log p(x\circ e^\theta)\ge\log p(x\circ e^\theta)-\theta\cdot x$, and
conversely the shift turns any $\theta$ into a feasible one with value
$\log p(x\circ e^\theta)-\theta\cdot x$. Thus
\begin{equation}\label{eq:rank-d-penalty-form}
f(x)=\inf_{\theta\in\R^n}\bigl\{\log p(x\circ e^\theta)-\theta\cdot x\bigr\}.
\end{equation}
Now, for any fixed $x\in P(\M)$, $\log p(x\circ e^\theta)=\log \left(\sum_{|S|=d} x^S c_S e^{\theta(S)}\right)$ is a \emph{log-sum-exp} function~\cite{BV04} and therefore, a convex function of $\theta$. Thus  $\log p(x\circ e^\theta)-\theta\cdot x$ is a convex function of $\theta$ for every fixed $x\in P(\M)$. For fixed $\theta$, the map $x\mapsto x\circ e^\theta$ is linear, and
$\log p(x\circ e^{\theta})-\theta^\top x$ is
concave in $x$. Now $f$ is defined to be a minimum of concave functions and thus concave.

Finally, we reformulate $f$ in the form given in the statement of the lemma. Observe that
coordinates with $x_i=0$
do not enter $p(x\circ e^\theta)$ or $\theta\cdot x$. Deleting them, we may assume
$x>0$. Substituting $\theta\mapsto\theta-\log x$ in
\eqref{eq:rank-d-penalty-form} gives
\[
 f(x)=\inf_{\theta\in\R^n}\bigl\{\log p(e^\theta)-\theta\cdot x\bigr\}
 +\sum_ix_i\log x_i
\]
as claimed.
\end{proof}

\subsubsection{Comparison with previous relaxation and self-reducibility}
 It is instructive to compare it with the program of~\cite{NS16, SV17, MNST20}, which for $r=d$ reads
\begin{equation}\label{eq:concave_program_r=d_MNST_det}
 \max_{x\in P(\M)}f^{old}(x):=\inf_{\theta\in\R^n:\ \theta(B)\geq 0\ \forall B\in\cB(\M)}
      \log\det\Bigl(\sum_{i} x_i e^{\theta_i} v_i v_i^\top\Bigr).
\end{equation}

Since any $x\in P(\M)$ is a convex combination of basis indicators $\one_B$ ($B \in \cB(\M)$), having $\theta(B)\ge 0$ for all $B\in\cB(\M)$ implies $x^\top \theta\ge 0$. Thus the infimum in~\eqref{eq:concave_program_r=d_det} is over a larger set of $\theta$, and thus
\[
 f(x)\le f^{\mathrm{old}}(x) \qquad \text{for all } x \in P(\M).
\]
Thus our relaxation is at least as strong. In fact, the inequality above can be strict for fractional $x$.

\paragraph{Self-Reducibility.} Crucially, $f^{old}(x)$ is not {\em self-reducible},
i.e., if some $x_i=1$, we cannot
fix it and continue rounding on the remaining fractional variables.
The following example is instructive.

\bigskip

\noindent {\bf Example.} Consider vectors   $v_1=e_1,v_2=e_1,v_3=e_2,v_4=e_3$ in $\R^3$, and let $\M$ be the uniform matroid of rank $3$ on $\{1,2,3,4\}$. Consider the fractional solution $x_1=x_2=1$ and $x_3=x_4=\frac12$. Clearly there is no integral solution of non-zero value
that picks both $v_1$ and $v_2$ (which equal $e_1$). However, $f^{old}(x)=\log (1/2)$.
In contrast, $f(x)=-\infty$ (see \cref{app:rank-d-example} for the calculations).

\medskip

We will show below that our program~\eqref{eq:concave_program_r=d_det} is always self-reducible.
This property will be crucial to the algorithm as well as its analysis, and it becomes clear once we view $f(x)$ through its convex dual, which is a maximum-entropy program. We describe this next.

\subsubsection{The support matroid $\N$ and the maximum-entropy dual.}
Let $\N$ be the linear matroid of $v_1,\ldots,v_n \in \R^d$: a set $S$ is independent in $\N$ if the vectors $\{v_i : i \in S\}$ are linearly independent. Equivalently, we have $c_S = \det(\sum_{i\in S} v_i v_i^\top) > 0$ if and only if $S\in\cB(\N)$. Hence the Newton polytope
$\conv\{\one_S:c_S>0\}$ of $p$ is the base polytope $P(\N)$ of the support matroid $\N$.

From now on, we let
\[
 K := P(\M) \cap P(\N)
\]
denote the feasible region of \eqref{eq:concave_program_r=d_det}.
We may assume $K \neq \varnothing$ (otherwise every feasible determinant is
zero, which is detectable via matroid intersection).

Using standard convex duality, we have the  dual description of $f$ in terms of
maximum-entropy distributions with marginals $x$. Recall that
$c_S=\det(\sum_{i\in S}v_iv_i^\top)$.

\begin{restatable}[Maximum-entropy dual]{lemma}{rankdentropyform}\label{lem:rank-d-entropy-form}
For every $x\in P(\N)$,
\begin{equation}\label{eq:rank-d-entropy-dual}
 f(x)
 =  \max_{\mu:\,\E_\mu[\one_S]=x} \sum_{S\in\cB(\N)}\mu(S)\log\frac{c_S}{\mu(S)} + \sum_{i} x_i\log x_i,
\end{equation}
where the maximum is over distributions $\mu$ supported on the sets $S$ with $c_S > 0$ and  $\E_{S\sim\mu}[\one_S] = x$. Additionally, given $x\in P(\N)$, let $F$ be the minimal face of $P(\N)$ containing $x$. Then there exists $\theta^\star\in \R^n$ such that $\mu^\star(S)\propto c_S e^{\theta^\star(S)}$ for each $S$ with $\one_S\in F$ and $\theta^\star$ and $\mu^\star$ are primal-dual optimal pairs.
\end{restatable}

\begin{proof}
By the definition of $f(x)$ in \eqref{eq:def_f_reformulation} and as $p(e^\theta) = \sum_{S} c_S e^{\theta(S)}$, we need to show that
\begin{equation}\label{eq:entropy_duality}
\inf_{\theta\in R^n} \Bigl(\log \Bigl(\sum_{S} c_S e^{\theta(S)} \Bigr)-\theta^T x\Bigr)
=  \max_{\mu:\,\E_\mu[\one_S]=x} \sum_{S\in\cB(\N)}\mu(S)\log\frac{c_S}{\mu(S)}.
\end{equation}
This follows from the following standard duality for maximum entropy distributions with given marginals.
A complete proof verifying the above duality is given in~\cref{app:rank-d-basic}.
\end{proof}

In particular, $f$ is self-reducible: if $x \in K$ has $x_i = 1$ (resp.\ $x_i = 0$), every set $S$ in the support of $\mu$ must contain $i$ (resp.\ exclude $i$) and $x_i\log x_i = 0$, so fixing $x_i \in \{0, 1\}$ simply contracts or deletes $i$ in both matroids $\M$ and $\N$.

\subsubsection{Curvature of $f$ and the Gibbs covariance matrix}
To round a fractional point $x \in K$, our algorithm relies on the Hessian $\nabla^2 f(x)$, which is governed by the covariance matrix $C$ of the maximum-entropy distribution $\mu_x$ in~\eqref{eq:rank-d-entropy-dual}. Crucially, $C$ is a \emph{graph
Laplacian}.\footnote{Recall that a symmetric matrix $L \in \R^{n \times n}$ is a \emph{graph Laplacian} if $L_{ij} \le 0$ for all $i \neq j$ and $L\one = 0$ (which implies $L \succeq 0$ and $L_{ii} = -\sum_{j \neq i} L_{ij} \ge 0$).}
\begin{restatable}[Entropy Curvature]{lemma}{entropycurv}
\label{lem:rank-d-entropy}
Let $x\in P(\N)$, let $F$ be the minimal face of $P(\N)$ containing $x$, and let
$T_F=\{y\in\R^n:x\pm ty\in F\text{ for some }t>0\}$ be its
tangent space. Then the maximizing distribution $\mu_x$ in~\eqref{eq:rank-d-entropy-dual} is supported on $\{S \in \cB(\N):\one_S\in F\}$, with mean  $\E_{\mu_x}[\one_S]=x$ and its covariance $C=\E_{\mu_x}[(\one_S-x)(\one_S-x)^\top]$ (with Moore–Penrose inverse $C^\dagger$) satisfies:
\begin{enumerate}[label=(\roman*)]
\item $\range C=T_F$, and
\begin{align}\label{eq:rank-d-curvature}
 v^\top\nabla^2f(x)v=-v^\top C^\dagger v+ \sum_{i:\,x_i>0} v_i^2/x_i \qquad(v\in T_F).
\end{align}
\item $C$ is a graph Laplacian matrix satisfying
\begin{align}\label{eq:rank-d-covariance}
 0\preceq C\preceq\diag(x),\qquad C_{ii}=x_i(1-x_i),\qquad
 C_{ij}\le0\ (i\ne j),\qquad C\one=0.
\end{align}
\end{enumerate}
\end{restatable}

We now explain why each part holds; the full
proof is in \cref{app:rank-d-entropy}.

\paragraph{Part (i).} Let $\mu_x$ be the maximizer in
\cref{lem:rank-d-entropy-form}; its mean is $x$ by definition. It is a
Gibbs measure: let $p_F(z)=\sum_{S:\,\one_S\in F}c_Sz^S$ be the
polynomial $p$ restricted to terms corresponding to sets $S$ with $1_S\in F$, and let $\theta$ minimize the inner problem of
\eqref{eq:concave_program_r=d_det} with $p_F$ in place of $p$. Then
\[
 \mu_x(S)\propto c_Sx^Se^{\theta(S)}
 =\det\Bigl(\sum_{i\in S}x_ie^{\theta_i}v_iv_i^\top\Bigr)
 \qquad(\one_S\in F).
\]
The optimality
condition for $\theta$ implies $\E_{\mu_x}\one_S= x$. The curvature identity
\eqref{eq:rank-d-curvature} follows from convex duality and is standard for maximum entropy distributions~\cite{WJ08}. The details are in
\cref{app:rank-d-entropy}.

\paragraph{The relations $C\succeq0$, $C_{ii}=x_i(1-x_i)$ and $C\one=0$.}
 The matrix $C$ is the covariance of the random indicator
vector $\one_S$ with $S\sim\mu_x$, so $C\succeq0$. Its $i$th coordinate
$\one[i\in S]$ is a Bernoulli variable with mean $x_i$, since $\mu_x$
has mean $x$, so $C_{ii}=x_i(1-x_i)$. Every
supported set has $|S|=d$, so $\one\cdot\one_S=d$ is constant and
$C\one=0$.

\paragraph{The inequalities $C\preceq\diag(x)$ and $C_{ij}\le0$.}
$C\preceq \diag(x)$ follows from concavity of $\log \det(.)$ and is closely related to $0$-spectral independence~\cite{AASV21}. We give a self-contained proof relying on optimality conditions of Gibbs measure in the Appendix. $C_{ij}\leq 0$ for $i\neq j$ is the negative correlation for these distributions ($d$-DPPs in the case of determinant). Finally, $C\mathbf{1}=0$ follows because the distribution is over sets of size exactly $d$. Thus $C$ is a graph Laplacian.

\subsection{Rounding via a bounded entropy regularizer}
We now prove the rounding bound of \cref{cor:det-max} for $r=d$. The algorithm is inspired by work in discrepancy theory and pipage rounding~\cite{Ban10,AS04,CCPV11}, and  recent work on partition matroids~\cite{BX26}.

Starting from an optimal solution $x^0$ of the relaxation~\eqref{eq:concave_program_r=d_det} that optimizes $f(x)$,
we will move $x$ to an integral basis $\one_B \in K$ while losing at most $O(d)$ in the objective.
Whenever a variable $x_i$ reaches $0$ or $1$, we fix it and continue on the corresponding lower-dimensional face. The \emph{self-reducibility} of $f$ is what allows us to reach an integral point; this feature is missing from previous relaxations such as~\eqref{eq:concave_program_r=d_MNST_det}.

Since $f(x)$ is already concave,
we will work with a \emph{regularized objective}
$\Psi(x)=f(x)-g(x)$
for an appropriately chosen function $g(x)$.
We want the function $\Psi(x)$ to satisfy the following
properties:

\medskip
\begin{enumerate}[label=(\roman*)]
\item \emph{Boundedness:} For all $x\in K$, we have $0\le g(x)\le\alpha d$ for some constant $\alpha$.
\smallskip
\item \emph{Positive curvature direction:} at every fractional $x\in K$, there
is a nonzero direction $v$ such that
for sufficiently small $t>0$, the points $x\pm tv$ are feasible and
\begin{equation}\label{eq:rank-d-local-improvement}
 \Psi(x+tv)+\Psi(x-tv)>2\Psi(x)
\end{equation}

\end{enumerate}
Informally,
property (ii) says that
at every fractional point $x$, $g$ is \emph{more} concave than $f$ in some direction $v$ of the tangent space, and thus we can move in the direction of $v$ (or $-v$) to improve $\Psi$. So we can walk in $K$ while increasing $\Psi$  until reaching an integral vertex $\one_B \in K$.
 The two properties directly give
\[
 f(\one_B)\ge\Psi(\one_B)\ge\Psi(x^0)\ge f(x^0)-\alpha d.
\]
where the first and last inequalities follow as  $g(\one_B)\geq 0$ and $g(x^0)\leq\alpha d$ (property (i)) and the second as our process only increases $\Psi$ (property (ii)).

A polynomial time discrete implementation of this procedure is given in \cref{cur:section}. Here, we focus on the idealized continuous dynamics. Now the only missing piece is the existence of $g$ satisfying the above properties.

\subsubsection{Designing the bounded entropy regularizer $g(x)$.}
By~\eqref{eq:rank-d-curvature}, $\nabla^2 f(x) = -C^\dagger + \diag(1/x_i)$ on the tangent space and it blows up as coordinates approach integral values.
A natural regularizer to dominate this curvature is binary entropy because it is minimized at the endpoints and has Hessian that blows up near $0$ and $1$.

 Unfortunately, over a ground set of size $n$, the binary entropy can be as large as $d\log (n/d)$ (say $x_i= d/n$ for each $i\in [n]$) which violates property (i). Thus we separate it into two parts:
\[
 H_+(x) := -\sum_{i=1}^n x_i\log x_i, \qquad
 H_-(x) := -\sum_{i=1}^n (1-x_i)\log(1-x_i).
\]
A simple calculation shows that $H_-(x)\leq d$ if $\sum_{i}x_i=d$ (see~\cref{lem:rank-d-correction-cost}) and only $H_+(x)$ can be significantly large.
Therefore we consider two different regularizers:
\[
 g_1=12H_-+2d,\qquad
 g_2=2H_++3H_-,
\]
and define our bounded entropy regularizer and regularized objective by
\begin{equation}\label{eq:rank-d-capped-potential}
 \begin{aligned}
 g(x)&=\min\{g_1(x),\;g_2(x)\},\\
 \Psi(x)&=f(x)-g(x)=\max\{f(x)-g_1(x),\;f(x)-g_2(x)\}.
 \end{aligned}
\end{equation}
The minimum of $g_1,g_2$ ensures that $g$ stays bounded even when $H_+$ is large.

The following lemma shows that $g$ satisfies the required properties.

\begin{lemma}\label{lem:rank-d-capped-properties}
The regularizer $g$ and the regularized potential $\Psi$ in
\eqref{eq:rank-d-capped-potential} satisfy properties (i) and (ii) with
$\alpha=14$.
\end{lemma}
We first state some bounds which follow from simple calculations; their proofs are in
\cref{app:rank-d-correction-cost}.

\begin{restatable}
[Regularizer bounds and Hessians]{lemma}{regularizerkdbound}\label{lem:rank-d-correction-cost}
For every $x\in K$ with $m = |A| = |\{i : 0 < x_i < 1\}|$,
\begin{equation}\label{eq:rank-d-correction-bounds}
 0 \le H_-(x) \le d \qquad \text{and} \qquad
 2H_+(x) - 9H_-(x) \le m/6.
\end{equation}
Both $H_+$ and $H_-$ vanish at integral points, $0 \le g(x) \le g_1(x) \le 14d$, and $g_1(x) < g_2(x)$ implies $m > 12d$. Moreover, for every vector $v$ supported on $A$,
\[
 v^\top\nabla^2g_1(x)v = -12\sum_{i\in A}\frac{v_i^2}{1-x_i}, \qquad
 v^\top\nabla^2g_2(x)v = -2\sum_{i\in A}\frac{v_i^2}{x_i} - 3\sum_{i\in A}\frac{v_i^2}{1-x_i}.
\]
\end{restatable}

Observe that \cref{lem:rank-d-correction-cost} implies that $0\leq g(x)\leq g_1(x)\leq 14d$ proving property (i) with $\alpha=14$.

\paragraph{Feasible directions on matroid faces.}
We next
state a characterization of the tangent spaces of faces of a matroid
base polytope.
Let $F \subseteq P(\N)$ and $Q \subseteq P(\M)$ be the minimal faces containing $x \in K$. A vector $v \in \R^n$ is a feasible direction ($x \pm tv \in K$ for small $t > 0$) iff $v \in T_F \cap T_Q$.

The lemma below (proved in \cref{app:rank-d-faces}) is standard
and follows from the fact that the tight rank inequalities of $Q \subseteq P(\M)$ partition $A$ into connected components $A_1, \dots, A_q$ of size $\ge 2$.

\begin{restatable}{lemma}{matroidtangent}
\label{lem:rank-d-faces}
Let $Q$ be a nonempty face of a matroid base polytope, let
$x\in\relint Q$, and set $A=\{i:0<x_i<1\}$. There is a partition
$A=A_1\mathbin{\dot\cup}\cdots\mathbin{\dot\cup}A_q$ with
$|A_j|\ge2$ for every $j$, and hence $q\le |A|/2$, such that
\[
 T_Q=\{v:v_i=0\ (i\notin A),\ v(A_j)=0\ (1\le j\le q)\}.
\]
\end{restatable}

\subsubsection{Finding a direction of positive curvature}
We next state our two direction lemmas, one for each branch of $\Psi$, and show how they imply \cref{lem:rank-d-capped-properties}.

\begin{lemma}[Positive curvature for $f - g_1$]\label{lem:rank-d-phase-one}
Suppose $d>0$. If $x\in K$ has $m\ge12d$ fractional coordinates,
there is a nonzero feasible two-sided direction $v\in T_F \cap T_Q$ such that
\[
 v^\top\nabla^2(f-g_1)(x)v>0.
\]
\end{lemma}

\begin{lemma}[Positive curvature for $f - g_2$]\label{lem:rank-d-phase-two}
If $x\in K$ is fractional, there is a nonzero feasible two-sided
direction $v\in T_F \cap T_Q$ such that
\[
 v^\top\nabla^2(f-g_2)(x)v>0.
\]
\end{lemma}

\begin{proof}[Proof of \cref{lem:rank-d-capped-properties}]
Property (i) ($0\leq g(x)\leq 14d$) was shown above.

For (ii), fix a fractional $x\in K$. Suppose first that
$g_1(x)<g_2(x)$. Then $g(x)=g_1(x)$, and $m>12d$ by
\cref{lem:rank-d-correction-cost}; let $v$ be the direction from
\cref{lem:rank-d-phase-one}. Since $g\le g_1$ everywhere, we have
$\Psi\ge f-g_1$, with equality at $x$. Hence, for sufficiently small
$t>0$,
\[
 \begin{aligned}
 \Psi(x+tv)+\Psi(x-tv)-2\Psi(x)
 &\ge(f-g_1)(x+tv)+(f-g_1)(x-tv)-2(f-g_1)(x)\\
 &=t^2v^\top\nabla^2(f-g_1)(x)v+o(t^2)>0.
 \end{aligned}
\]
Otherwise $g(x)=g_2(x)$, and the same argument using \cref{lem:rank-d-phase-two} gives
\eqref{eq:rank-d-local-improvement}.
\end{proof}

It remains to prove \cref{lem:rank-d-phase-one,lem:rank-d-phase-two}.
Both proofs are based on a careful dimension counting argument. The idea is the following.

Fix $x\in K$ and let $F$ and $Q$ be its minimal faces in $P(\N)$ and
$P(\M)$, respectively. Let $C$ denote the covariance from
\cref{lem:rank-d-entropy}, $A=\{i:0<x_i<1\}$ be the set of fractional variables, and $m=|A|$.
By \cref{lem:rank-d-faces}, the face $Q$
gives a partition $A_1,\ldots,A_q$ of $A$ with $q\le m/2$. Since
$\range\, C=T_F$, any nonzero $v\in\range\, C$ with $v(A_j)=0$ for all
$j$ is a feasible two-sided direction: $x\pm tv\in K$ for all
sufficiently small $t>0$.
Even though $v$ is constrained to an arbitrary subspace of dimension $m-q\geq m/2$, we will show that there are enough directions where the positive curvature of $-g$ dominates the negative curvature of $f$.

\begin{proof}[Proof of \cref{lem:rank-d-phase-one}]
 By
\eqref{eq:rank-d-curvature} and \cref{lem:rank-d-correction-cost},
every feasible direction $v$ satisfies
\[
 v^\top\nabla^2(f-g_1)(x)v
 =\sum_{i\in A}\frac{v_i^2}{x_i}+12\sum_{i\in A}\frac{v_i^2}{1-x_i}
   -v^\top C^\dagger v .
\]
Since $\sum_{i\in A}v_i^2/(1-x_i)>\norm v^2$ for $v\ne0$, it suffices to
find a nonzero feasible direction $v$ with
\begin{equation}\label{eq:rank-d-phase-one-goal}
 v^\top C^\dagger v<\sum_{i\in A}\frac{v_i^2}{x_i}+12\norm v^2=: v^\top H v,
\end{equation}
where $H=\diag(1/x_A)+ 12 I$.

Let $v=Cu$. We now claim it is sufficient to find $u$ such that
$$ u^\top C u> u^\top H^{-1} u>0.$$
By Cauchy--Schwarz and $C C^\dagger C = C$, we have
\begin{align*}
    v^\top H v\geq \frac{(u^\top v)^2}{u^\top H^{-1}u}> \frac{(u^\top v)^2}{u^\top C u}=\frac{(u^\top C u)^2}{u^\top C u} =u^\top C u = v^\top C^\dagger v,
\end{align*}
and thus it suffices to find $u$ such that
$ u^\top C u> u^\top H^{-1} u >0.$

Observe that $H^{-1}$ is a diagonal matrix with $H^{-1}_{ii}=x_i/(12x_i+1)$ for each $i\in A$.
Let $D=\diag(x_A)$ and set $\Lambda=\diag\left((x_i+1/12)^{1/2}/x_i\right)_{i\in A}$, so that $\Lambda(D-H^{-1})\Lambda=I$.

Writing $u=\Lambda z$, and as $C \preceq D$ by~\eqref{eq:rank-d-covariance}, it suffices to find $z$ such that $z^\top \Lambda(C-H^{-1})\Lambda z> 0$.
Using $C_{ii}=x_i-x_i^2$, and $s:=x(A)\le d\le m/12$,
\begin{align*}
\tr(\Lambda(C-H^{-1})\Lambda)&=\sum_{i\in A}\frac{x_i+1/12}{x_i^2} \left(x_i-x_i^2-\frac{x_i}{12x_i+1}\right) \\
&=\sum_{i\in A}\frac{x_i+1/12}{x_i^2} \frac{12x_i^2}{12x_i+1}- \sum_{i\in A}\left( x_i+\frac{1}{12}\right) \\
&=\frac{11}{12}|A|-\sum_{i\in A} x_i= \frac{11m}{12}-s\geq \frac{5m}{6} \tag{as $s\leq m/12$}
\end{align*}
As  $\Lambda(C-H^{-1})\Lambda\preceq \Lambda(D-H^{-1})\Lambda \preceq I$, the maximum eigenvalue of $\Lambda(C-H^{-1})\Lambda$ is at most $1$, and thus by the trace lower bound, it has at least $5m/6$ (strictly) positive eigenvalues. Since $\Lambda$ is invertible, the same holds for $C-H^{-1}$.

Let $P$ be the span of the eigenvectors of $C-H^{-1}$ with positive eigenvalues, so $\dim P\ge 5m/6$, and let $W:=\{u\in\R^A:\ \one_{A_j}^\top Cu=0\ \forall j=1,\ldots, q\}$. As $\dim W\geq m/2$, we have $\dim(P\cap W)\ge m/3>0$, and thus any nonzero $u\in P\cap W$ has $u^\top(C-H^{-1})u>0$, and $v=Cu$ is a feasible direction.
\end{proof}

To prove~\cref{lem:rank-d-phase-two}, we use the Laplacian structure of $C$ through
the following lemma.

\begin{lemma}[Graph Laplacian subspace bound]\label{lem:rank-d-laplacian}
Let $L\in \R^{m\times m}$ be a graph Laplacian, i.e., $L$ is
symmetric, $L_{ij}\le0$ for $i\ne j$, and $L\one=0$. Suppose
$D_L=\diag(L_{ii})$ is positive definite. Then there is a subspace
$U\subseteq\range L$ of dimension at least $\lceil m/2\rceil$ such
that every $v\in U$ satisfies $\sum_{i=1}^m v_i=0$ and
\[
 v^\top L^\dagger v\le2v^\top D_L^{-1}v.
\]
\end{lemma}
\begin{proof}
Consider the complete weighted graph on vertex set $[m]$ and with weights $w_{ij}=-L_{ij}\ge0$, so that $L_{ii}=\sum_{j\ne i}w_{ij}$ and
$u^\top Lu=\sum_{i<j}w_{ij}(u_i-u_j)^2$. Choose a maximum-weight cut
of the graph with edge weights $w_{ij}$, and let $W$ be its larger
side, so $|W|\ge\lceil m/2\rceil$. Each vertex has at least half its
weighted degree across the cut, since otherwise moving it to the other
side improves the cut. Hence, for $u$ supported on $W$, keeping only
the edges across the cut,
\[
 u^\top Lu=\sum_{i<j}w_{ij}(u_i-u_j)^2\ge\sum_{i\in W}u_i^2\sum_{j\notin W}w_{ij}
 \ge\tfrac12u^\top D_Lu.
\]
Consider the set of vectors $U=\{v\in \R^m: v=Lu\text{ with $u$ supported on $W$}\}$. Then $\dim U=|W|$, $U\subseteq\range L$, and
$\sum_iv_i=\one^\top Lu=0$.
For any $v=Lu$ with $u$ supported on $W$, the Cauchy-Schwarz inequality gives
\[
 (u^\top Lu)^2=(u^\top v)^2
 \le(u^\top D_Lu)(v^\top D_L^{-1}v)
 \le2(u^\top Lu)\,v^\top D_L^{-1}v.
\]
Dividing by $u^\top L u$, we get
$v^\top L^\dagger v=u^\top Lu\le2v^\top D_L^{-1}v$.
\end{proof}

\begin{proof}[Proof of \cref{lem:rank-d-phase-two}]
By \cref{lem:rank-d-entropy}, $C$ is a graph Laplacian on $A$ with
$C_{ii}=x_i(1-x_i)>0$. \Cref{lem:rank-d-laplacian} with $L=C$ gives a
subspace $U\subseteq\range C$ of dimension at least $\lceil m/2\rceil$
on which
\[
 v^\top C^\dagger v\le2\sum_{i\in A}\frac{v_i^2}{x_i(1-x_i)}.
\]
Every $v\in U$ has $v(A)=0$, so at most $q-1$ of the equations
$v(A_j)=0$ are independent on $U$. Since $\lceil m/2\rceil>q-1$, some
nonzero $v\in U$ satisfies all of them and is a feasible direction.
By \eqref{eq:rank-d-curvature} and
\cref{lem:rank-d-correction-cost},
\[
 \begin{aligned}
 v^\top\nabla^2(f-g_2)(x)v
 &=\sum_{i\in A}\frac{v_i^2}{x_i}-v^\top C^\dagger v
   +2\sum_{i\in A}\frac{v_i^2}{x_i}+3\sum_{i\in A}\frac{v_i^2}{1-x_i}\\
 &=3\sum_{i\in A}\frac{v_i^2}{x_i(1-x_i)}-v^\top C^\dagger v \ge\sum_{i\in A}\frac{v_i^2}{x_i(1-x_i)}>0.
 \end{aligned}
\qedhere \]
\end{proof}

This completes the proof of \cref{lem:rank-d-phase-one,lem:rank-d-phase-two} and thus \cref{cor:det-max} for the case $r=d$.

\section{Real Stable Polynomials and General Rank}\label{sec:continuous}
In this section, we consider the general polynomial optimization problem. Let $p(z_{1},\dots,z_{n})$ be a homogeneous multiaffine real stable polynomial of degree $d$,
and let $\mathcal{M}$ be a matroid on $[n]$ of rank $r \ge d$ given by an independence oracle. Our goal is to find a basis $B$ of $\M$ to maximize $p(\one_B)$. We prove Theorem~\ref{thm:main-stable} where our approach builds on determinant maximization discussed in the previous section.

\subsection{Preliminaries}

We first begin with the definition of stable polynomials as well as their properties that will be utilized. A polynomial $p(z_1,\ldots, z_n)$ with real coefficients is called stable if it has no roots in the upper half-plane, i.e., for each $(z_1,\ldots, z_n)\in \C^n$ with $\text{Im}(z_i)>0$, we have $p(z_1,\ldots, z_n)\neq 0$ where $\text{Im}(z)$ is the imaginary part of a complex number $z\in \C$. Real stable polynomials generalize \emph{real-rooted} polynomial: an univariate real stable polynomial is real-rooted iff it is real stable.
In this work, we focus on multi-affine degree $d$-homogeneous polynomials $p$ which have all non-negative coefficients. The classical examples for multi-affine stable polynomials include
$p(z_1,\ldots, z_n)=\det\left(\sum_{i=1}^n z_i v_i v_i^\top\right)$ as well as elementary symmetric polynomials $p(z_1,\ldots, z_n)=\sum_{S\subseteq [n]:|S|=d} \prod_{i\in S} z_i$.

We state the following basic properties of stable polynomials without proof. We refer the reader to Borcea, Br{\"a}nd{\'e}n and Liggett~\cite{BBL09} for a detailed treatment of stable polynomials.

\begin{lemma}\label{lem:stable}
    Let $p(z_1,\ldots,z_n)=\sum_{S}c_S z^S$ be a multi-affine homogeneous degree-$d$ stable polynomial.

\smallskip

1. Then $\{S:c_S>0\}$ form the basis of a matroid.

    2. $\log p(z)$ is a concave function of $z$.

        3. (Rayleigh Property) For $x\in \R^n$, we have $\frac{\partial p(z)}{\partial z_j}|_{z=x}\cdot \frac{\partial p(z)}{\partial z_i}|_{z=x} \geq \frac{\partial^2 p(z)}{\partial z_i\partial z_j}|_{z=x}  p(x)$.
\end{lemma}

We let $\N$ denote the matroid formed by the sets with positive coefficients of $p(z_1,\ldots,z_n)$ of rank $d$. Recall that, this is a different matroid than the constrained matroid $\M$ of rank $r$. In the determinant setting $p(z)=\det\left(\sum_{i=1}^n z_i v_i v_i^\top\right)$, it corresponds to the linear matroid defined by the vectors $v_1,\ldots,  v_n$.  We follow the same plan as in the previous section and begin with a new convex relaxation for the problem.

\subsection{The convex relaxation for general rank}\label{sec:general-relaxation}
When $r>d$, a fractional basis $x\in P(\M)$ has $\sum_ix_i=r$, while
the polynomial $p$ has degree $d$. We therefore use \emph{two vectors}: a fractional basis $x$, which we
round, and a vector $a\in P(\N)$, which certifies the value of $x$.
As before, let $x\circ e^\theta=(x_ie^{\theta_i})_i$, the
relaxation is
\begin{equation}\label{eq:general-relaxation}
 \mathrm{REL}=\max_{(a,x)\in\cR}f(a,x),\qquad
 f(a,x)=\inf_{\theta\in\R^n:\,a^\top\theta\ge0}\log p(x\circ e^\theta),
\end{equation}
where
\[
 \cR=\{(a,x)\in P(\N)\times P(\M):a\le x\}.
\]
For determinant maximization, the convex program specializes to
\begin{equation}\label{eq:general-relaxation-det}
 \mathrm{REL}=\max_{(a,x)\in\cR}\ \inf_{\theta\in\R^n:\,a^\top\theta\ge0}
 \log\det\Bigl(\sum_i x_ie^{\theta_i}v_iv_i^\top\Bigr).
\end{equation}
When $r=d$, the
constraints $a\le x$ and $\sum_ia_i=d=\sum_ix_i$ force $a=x$, and
\eqref{eq:general-relaxation} becomes the program
\eqref{eq:concave_program_r=d_det} of \cref{sec:rank-d}. The main challenge is that a fractional $a$ certifies the objective of $x$ even for an integral solution. In the next lemma, we show this construction certifying that we have a valid relaxation.

\begin{lemma}[Relaxation]\label{lem:general-relaxation}
For every basis $B$ of $\M$ and every $a$ with $(a,\one_B)\in\cR$, we
have $f(a,\one_B)\le\log p(\one_B)$, with equality for some such $a$
when $p(\one_B)>0$. In particular, $\mathrm{REL}\ge\log\OPT$.
\end{lemma}
\begin{proof}
Let $B$ be a basis of $\M$ and $(a,\one_B)\in\cR$. Setting $x=\one_B$
removes every set $S$ that is not contained in $B$, so
\[
 p(\one_B\circ e^\theta)=\sum_{S\subseteq B}c_Se^{\theta(S)}.
\]
Taking $\theta=0$ gives $f(a,\one_B)\le\log p(\one_B)$.

Now suppose $p(\one_B)>0$, and let $a$ be the mean of the distribution
$\mu_B(S)=c_S/p(\one_B)$ on the sets $S\subseteq B$:
\[
 a_i=\frac{1}{p(\one_B)}\sum_{S\subseteq B:\,i\in S}c_S
 =\frac{\partial_ip(\one_B)}{p(\one_B)}\quad(i\in B),\qquad
 a_i=0\quad(i\notin B).
\]
Since $\mu_B$ is a distribution on bases of $\N$ contained in $B$, we
have $a\in P(\N)$ and $a\le\one_B$, so $(a,\one_B)\in\cR$. The function
$g(\theta)=\log\sum_{S\subseteq B}c_Se^{\theta(S)}$ is convex, and its
gradient at $\theta=0$ is $a$. Hence, for every $\theta$ with
$a^\top\theta\ge0$,
\[
 g(\theta)\ge g(0)+a^\top\theta\ge\log p(\one_B).
\]
Hence $f(a,\one_B)=\log p(\one_B)$. Taking $B$ optimal gives
$\mathrm{REL}\ge\log\OPT$.
\end{proof}

Observe that the witness $a$ can be fractional even when $x$ is integral. We now give a modified characterization alongside proving concavity of $f$ in $(a,x)$.
\begin{lemma}\label{lem:general-concavity}
 We have
\begin{equation} f(a,x)=\inf_{\theta\in\R^n}\bigl\{\log p(e^\theta)-\theta\cdot a\bigr\}
 +\sum_ia_i\log x_i .
\end{equation}
Additionally, $f$ is a concave function of $(a,x)$ and the inner minimization over $\theta$ is a convex problem. Thus $\max_{(a,x)\in \cR} f(a,x)$ can be optimized in polynomial time.
\end{lemma}

\begin{proof}
    Let $(a,x)\in\cR$, so $\sum_ia_i=d$. Since $p$ is homogeneous of
degree $d$, replacing $\theta$ by $\theta-\frac{\theta\cdot a}{d}\one$
lowers $\log p(x\circ e^\theta)$ by $\theta\cdot a$ and makes
$\theta\cdot a=0$. Hence the constraint $a^\top\theta\ge0$ in
\eqref{eq:general-relaxation} can be replaced by a penalty:
\begin{equation}\label{eq:general-penalty-form}
 f(a,x)=\inf_{\theta\in\R^n}\bigl\{\log p(x\circ e^\theta)-\theta\cdot a\bigr\}.
\end{equation}
Observe that for fixed $(a,x)\in \cR$, $\log p(x\circ e^\theta)-\theta\cdot a$ is a convex function of $\theta$ and additionally, for a fixed $\theta$, it is a concave function of $(x,a)$ using~\cref{lem:stable}. Thus maximizing $f$ is a concave optimization problem and can be done in polynomial time.

We now show the reformulation as it appears in the statement of the lemma.  Coordinates with $x_i=0$ also have $a_i=0$. They do not enter
$p(x\circ e^\theta)$ or $\theta\cdot a$, and no distribution with mean
$a$ uses them, so we may delete them and assume $x>0$. Substituting
$\theta\mapsto\theta-\log x$ in \eqref{eq:general-penalty-form} gives
\[
 f(a,x)=\inf_{\theta\in\R^n}\bigl\{\log p(e^\theta)-\theta\cdot a\bigr\}
 +\sum_ia_i\log x_i .
\qedhere \]
\end{proof}

Again we compare with the relaxation of~\cite{MNST20}, which for
determinant maximization reads
\begin{equation}\label{eq:general-MNST-det}
 \max_{x\in P(\M)}f^{old}(x),\qquad
 f^{old}(x)=\inf_{\theta\in\R^n:\ \theta(S)\ge0\ \forall S\in\mathcal I_d(\M)}
 \log\det\Bigl(\sum_ix_ie^{\theta_i}v_iv_i^\top\Bigr),
\end{equation}
where $\mathcal I_d(\M)$ is the family of independent sets of $\M$ of
size $d$; for $r=d$ these are the bases of $\M$, and
\eqref{eq:general-MNST-det} is \eqref{eq:concave_program_r=d_MNST_det}.
For every $(a,x)\in\cR$, we have
\[
 f(a,x)\le f^{old}(x).
\]
Indeed, $a\le x$ gives $a(T)\le x(T)\le r_\M(T)$ for every
$T\subseteq[n]$, and $\sum_ia_i=d$. Hence $a$ lies in the base polytope
of the truncation of $\M$ to rank $d$, whose bases are the sets in
$\mathcal I_d(\M)$~\cite{Sch03}. Writing $a$ as a convex combination of
their indicator vectors shows that every $\theta$ feasible for
\eqref{eq:general-MNST-det} satisfies $a^\top\theta\ge0$, so our inner
minimization is over a larger set. The difference is that the
constraint on $\theta$ in \eqref{eq:general-relaxation} depends on the
witness $a$, which is tied to $x$ by $a\le x$, while in
\eqref{eq:general-MNST-det} it depends only on $\M$.

As in
\cref{sec:rank-d}, we also have a dual description in terms of
maximum-entropy distributions. The proof is immediate from~\eqref{eq:entropy_duality}.

\begin{lemma}[Maximum-entropy dual]\label{lem:general-entropy-form}
For every $(a,x)\in\cR$,
\[
 f(a,x)=E_p(a)+\sum_ia_i\log x_i
 =\max_\mu\sum_S\mu(S)\log\frac{c_Sx^S}{\mu(S)},
 \qquad
 E_p(a)=\max_\mu\sum_S\mu(S)\log\frac{c_S}{\mu(S)},
\]
where the maxima are over distributions $\mu$ on the sets $S$ with
$c_S>0$ and $\E_\mu\one_S=a$, and a term with $a_i=x_i=0$ is zero.
\end{lemma}
In words, $f(a,x)$ is computed by choosing a distribution $\mu$ on
the supported sets whose marginals are $\Pr_\mu[i\in S]=a_i$. The
constraint $a\le x$ says that each element $i$ lies in the random set
$S\sim\mu$ with probability at most $x_i$.

As in \cref{sec:rank-d}, the curvature of $f$ is governed by a
covariance matrix. We apply \cref{lem:rank-d-entropy} at $a$ and the details are in~\cref{app:general-basic}. Observe that the only property of the determinantal polynomial used in \cref{lem:rank-d-entropy} was the log-concavity and Rayleigh property, both of which also hold for stable polynomials (\cref{lem:stable}).

\begin{restatable}[Entropy Curvature]{lemma}{entropyform}\label{lem:general-curvature}
Let $a\in P(\N)$, let $F$ be the minimal face of $P(\N)$ containing
$a$, let $T_F=\{y\in\R^n:a\pm ty\in F\text{ for some }t>0\}$ be its
tangent space, and let $C=\E_{\mu_a}[(\one_S-a)(\one_S-a)^\top]$ be the covariance
of the maximizing distribution $\mu_a$ in the definition of $E_p(a)$.
Then $\range C=T_F$,
\begin{equation}\label{eq:general-curvature}
 v^\top\nabla^2E_p(a)v=-v^\top C^\dagger v\qquad(v\in T_F),
\end{equation}
and
\[
 0\preceq C\preceq\diag(a),\qquad C_{ii}=a_i(1-a_i),\qquad
 C_{ij}\le0\ (i\ne j),\qquad C\one=0.
\]
In particular, $C$ is a graph Laplacian matrix.
\end{restatable}

\paragraph{Discussion.}
As in \cref{sec:rank-d}, the relaxation is self-reducible. If $x_i=1$,
the constraint $a_i\le x_i$ is vacuous; if $x_i=0$, then $a_i=0$. In
both cases the term $a_i\log x_i$ vanishes, so fixing coordinates of
$x$ yields a program of the same form on the remaining coordinates.

\subsection{Rounding with a Regularized Objective}\label{sec:general-rounding}
As in \cref{sec:rank-d}, we construct a regularized objective $\Psi=f-g$ on
$\cR$ and increase it, starting from an optimal solution
$(a^0,x^0)$ of \eqref{eq:general-relaxation}. We round only the vector $x$, not the marginal vector $a$: $x$ is the
fractional indicator vector of the basis we finally select, while $a$
only certifies the value of $x$. Indeed, as we saw in \cref{lem:general-relaxation}, the optimal $a$ need not be integral. Thus when we fix $x_i=1$, we carry the variable $a_i$ and do not fix it.

For the general rank case, we need to add an additional step to the rounding algorithm as compared to \cref{sec:rank-d}. Instead of working with vector $x$, here we maintain the vector $(a,x)$. We first make sure that $(a,x)$ is \emph{proportional}. This can be ensured while improving the regularized objective and uses \emph{first-order optimality}. For a proportional $(a,x)$, the variables $x$ are proportional to $a$ and thus implied by $a$. Thus, the objective function can be cast in terms of $a$ variables alone and the objective function becomes (nearly) identical to one in \cref{sec:rank-d}. Applying the identical argument, there is always a local improvement based on second-order optimality criteria.

Formally, we seek a regularized objective $\Psi=f-g$ with the following
properties, for a constant $\alpha$:
\begin{enumerate}[label=(\roman*)]
\item \emph{Bounded regularizer:} $0\le g(a,x)\le\alpha d$.
\item \emph{Local improvement (first order):} if $(a,x)\in\cR$ is not
proportional (see below), there are $i,j$ such that
$(a,x+\varepsilon(\one_i-\one_j))$ is feasible and
\[
 \Psi\bigl(a,x+\varepsilon(\one_i-\one_j)\bigr)\geq \Psi(a,x)
\]
for all sufficiently small $\varepsilon>0$.
\item \emph{Local improvement (second order):} at every proportional
pair $(a,x)$ such that $x$ has a fractional coordinate, there is a nonzero direction $(v,w)$
such that $(a,x)\pm t(v,w)$ is feasible and
\begin{equation}\label{eq:general-local-improvement}
 \Psi(a+tv,x+tw)+\Psi(a-tv,x-tw)>2\Psi(a,x)
\end{equation}
for all sufficiently small $t>0$.
\end{enumerate}
These properties give the desired rounding bound. By (ii) and (iii),
we can increase $\Psi$ until $x$ reaches an integral point $\one_B$. Since
$g\ge0$, \cref{lem:general-relaxation} and property (i) give
\[
 \log p(\one_B)\ge f(a,\one_B)\ge\Psi(a,\one_B)\ge\Psi(a^0,x^0)
 \ge f(a^0,x^0)-\alpha d .
\]
A finite implementation of this procedure is given in
\cref{cur:section}. It remains to describe the directions and to
define $g$.

\paragraph{Proportional directions.}\label{sec:proportional-walk}
During the walk, every matroid inequality that becomes tight is
retained thereafter and the dimension of the face we are walking on reduces over time. Let $F$ and $Q$ be the minimal faces of $P(\N)$
and $P(\M)$ containing $a$ and $x$, respectively. Write
\begin{equation}\label{eq:active-sets}
 A=\{i:0<x_i<1\},\qquad H=\{i:x_i=1\},\qquad
 Z=\{i:x_i=0\},\qquad m=|A|.
\end{equation}
We call the coordinates in $A$ fractional. Observe that $a_i=0$ for $i\in Z$ and $a_i\leq 1$ for $i\in H$ and $a_i\leq x_i$ for $i\in A.$ By
\cref{lem:rank-d-faces}, the face $Q$ gives a partition
$A_1,\ldots,A_q$ of $A$ with $q\le m/2$. Any $w\in \R^n$, supported on $A$, satisfying $w(A_j)=0$ for each $j$, gives a direction where $x+\epsilon w$ and $x-\epsilon w$ are both feasible in $P(\M)$ for some $\epsilon>0$.

We call $(a,x)$ \emph{proportional} if
\begin{equation}\label{eq:proportional-ratios}
 \frac{a_i}{x_i}=\frac{a_j}{x_j}>0\qquad(i,j\in A_\ell,\ 1\le\ell\le q).
\end{equation}

\paragraph{The regularizer.}
Define
\begin{equation}\label{eq:selection-corrections}
 \begin{aligned}
 H_+(a,x)&=-\sum_ia_i\log x_i,\\
 H_-(a,x)&=\sum_i\Bigl[(x_i-a_i)\log\Bigl(1-\frac{a_i}{x_i}\Bigr)
 -(1-a_i)\log(1-a_i)\Bigr],
 \end{aligned}
\end{equation}
with zero terms when $x_i=0$. Both have the form
$\sum_i\bigl[h(a_i)-x_ih(a_i/x_i)\bigr]$, with $h_+(t)=-t\log t$ and
$h_-(t)=-(1-t)\log(1-t)$, respectively. When $a=x$, these are the
functions $H_+(x)$ and $H_-(x)$ of \cref{sec:rank-d}, and $f=E_p-H_+$ by
\cref{lem:general-entropy-form}. Let
\[
 g_1(a,x)=12H_-(a,x)+2d,\qquad g_2(a,x)=2H_+(a,x)+3H_-(a,x).
\]
We use the regularizer $g$ and regularized objective $\Psi$ defined as follows:
\begin{equation}\label{eq:potentials}
 \begin{aligned}
 g(a,x)&=\min\{g_1(a,x),\;g_2(a,x)\},\\
 \Psi(a,x)&=f(a,x)-g(a,x)
 =\max\{(f-g_1)(a,x),\;(f-g_2)(a,x)\}.
 \end{aligned}
\end{equation}

The main lemma that remains to be shown is as follows.
\begin{lemma}\label{lem:general-capped-properties}
The regularizer $g$ and the regularized objective $\Psi$ in \eqref{eq:potentials}
satisfy properties (i)--(iii) with $\alpha=14$.
\end{lemma}

We prove the lemma at the end of this subsection. We first state the
bounds on $H_+$ and $H_-$; the proof is in \cref{app:general-basic} analogous to \cref{lem:rank-d-correction-cost}.

\begin{restatable}{lemma}{correctioncost}
\label{lem:correction-cost}
For $(a,x)\in\cR$ where $x$ has at most $m$ fractional coordinates,
\[
 H_+(a,x)\ge0,\qquad 0\le H_-(a,x)\le d,\qquad
 2H_+(a,x)-9H_-(a,x)\le m/6.
\]
In particular,
$g_1(a,x)<g_2(a,x)$ implies $m>12d$.
\end{restatable}

Observe that \cref{lem:correction-cost} implies
$0\le g\le g_1\le14d$, proving property (i) with $\alpha=14$. Property (ii) is the following
lemma: if a pair is not proportional, a simple exchange improves the
regularized objective. This is a direct consequence of first order optimality conditions.

\begin{lemma}[Exchange step]\label{lem:proportional-exchange}
Let $(a,x)\in\cR$, and suppose that $a_i/x_i>a_j/x_j$ for some $i,j$ in
the same component $A_\ell$. Then
$(a,x+\varepsilon(\one_i-\one_j))\in\cR$ and
$\Psi\bigl(a,x+\varepsilon(\one_i-\one_j)\bigr)>\Psi(a,x)$ for all
sufficiently small $\varepsilon>0$.
\end{lemma}
\begin{proof}
The vector $\one_i-\one_j$ is supported on $A$ and sums to zero on each
$A_\ell$, so $x+\varepsilon(\one_i-\one_j)$ remains on the face $Q$ of $P(\M)$ for small
$\varepsilon>0$. Observe that only $x_j$ decreases, and $a_j/x_j<a_i/x_i\le1$ gives
$a_j<x_j$, so $a\le x$ is preserved.

At fixed $a$, by \eqref{eq:selection-corrections}, each of $f-g_1$ and
$f-g_2$ is a function of $a$ plus a positive combination of the sums
$\sum_kx_kh_+(a_k/x_k)$ and $\sum_kx_kh_-(a_k/x_k)$. Writing
$\rho_k=a_k/x_k$, a direct computation gives
\[
 \frac{\partial}{\partial x_k}\bigl[x_kh_+(\rho_k)\bigr]=\rho_k,\qquad
 \frac{\partial}{\partial x_k}\bigl[x_kh_-(\rho_k)\bigr]=-\log(1-\rho_k)-\rho_k .
\]
Both are increasing functions of $\rho_k$, and $\rho_i>\rho_j$, so the
derivative of each sum along $\one_i-\one_j$ is positive. Both branches
of $\Psi$ therefore strictly increase for small $\varepsilon>0$, and so
does their maximum $\Psi$.
\end{proof}

For property (iii), we focus only on a proportional pair that is guaranteed by (ii). At a proportional pair, the value of fractional $x$ variables must change proportionally if corresponding $a$ variables change. Thus,  we can rewrite the regularized objective $\Psi$ as a function of $a$ as $x$ is fully determined along the fixed ratio line. In terms of $a$ variables, the $\Psi$ then becomes nearly the same form of the regularized objective seen in \cref{sec:rank-d}. Using second order optimality conditions, we can find a direction that improves $\Psi$. There is only one minor issue that variables $x_i=1$ must stay there while the corresponding $a_i$ variables may change. We combine these coordinates into a single \emph{vertex} to reformulate the Laplacian matrix $C$ and apply essentially the same argument. We present the formal argument below.

At a proportional pair, let
$\rho_j$ be the common value of $a_i/x_i$ on $A_j$. We call $v$
\emph{balanced} if
\begin{equation}\label{eq:balance-equations}
 v\in T_F,\qquad v(A_j)=0\quad(1\le j\le q),
\end{equation}
and move $x$ along
\begin{equation}\label{eq:proportional-move}
 w_i=v_i/\rho_j\quad(i\in A_j),\qquad w_i=0\quad(i\notin A).
\end{equation}
The line $(a,x)+t(v,w)$ keeps the pair proportional, so it remains balanced for
small $|t|$. Observe that there are coordinates in $H$, where $x_i=1$, which will change in vector $a$ but remain fixed for vector $x$.

If we restrict the movement to this fixed-ratio line and reformulate the regularized objective $\Psi$, the terms
with $x_i\in\{0,1\}$ vanish and $x_i=a_i/\rho_j$ on $A_j$, so
\cref{lem:general-entropy-form} and \eqref{eq:selection-corrections}
give for some constants $c_1,c_2$,
\begin{align}
 f(x,a)-g_1(a,x)=E_p(a)-\sum_{i\in A}h_+(a_i)-12\sum_{i\in A}h_-(a_i)+c_1\\
 f(x,a)-g_2(a,x)=E_p(a)-3\sum_{i\in A}\bigl(h_+(a_i)+h_-(a_i)\bigr)+c_2.
\end{align}

These are the two branches of \cref{sec:rank-d}, with $a$ in place of
$x$ and the sums restricted to $A$. The term $E_p(a)$ is defined as the value of the maximum entropy distribution over the whole marginal vector $a$, including coordinates in $H$. With \eqref{eq:general-curvature},
this gives the following lemma.

\begin{lemma}\label{lem:general-move-curvature}
For a proportional pair, a balanced $v$, and $w$ as in
\eqref{eq:proportional-move},
\begin{equation}\label{eq:potential-curvatures}
 \begin{aligned}
 \left.\frac{d^2}{dt^2}(f-g_1)(a+tv,x+tw)\right|_{t=0}
 &=\sum_{i\in A}\frac{v_i^2}{a_i}+12\sum_{i\in A}\frac{v_i^2}{1-a_i}-v^\top C^\dagger v,\\
 \left.\frac{d^2}{dt^2}(f-g_2)(a+tv,x+tw)\right|_{t=0}
 &=3\sum_{i\in A}\frac{v_i^2}{a_i(1-a_i)}-v^\top C^\dagger v.
 \end{aligned}
\end{equation}
\end{lemma}

As in \cref{sec:rank-d}, it remains to find directions of positive
curvature for each branch of $g$. For the first case, we have the following lemma.

\begin{lemma}\label{lem:phase-one-direction}
If a proportional pair has $m\ge12d>0$ fractional coordinates, there is
a nonzero balanced $v$ for which
\begin{align}
 \left.\frac{d^2}{dt^2}(f-g_1)(a+tv,x+tw)\right|_{t=0} >0.
 \end{align}
\end{lemma}

The proof of~\cref{lem:phase-one-direction} follows essentially using the same argument as in \cref{lem:rank-d-phase-one}: using $C_{AA}$, the principal submatrix, in lieu of $C$ and $a$ in place of $x$ in \cref{lem:rank-d-phase-one}. While $C_{AA}$ is not Laplacian, the same argument applies.

For the second branch of $g$, we have a similar lemma as \cref{lem:rank-d-phase-two}. The presence of coordinates not in $A$ must be handled carefully as we do in the following lemma.
\begin{lemma}\label{lem:phase-two-direction}
If $x$ has a fractional coordinate at a proportional pair, there is a
nonzero balanced $v$ for which
\[
 \left.\frac{d^2}{dt^2}(f-g_2)(a+tv,x+tw)\right|_{t=0}
 =3\sum_{i\in A}\frac{v_i^2}{a_i(1-a_i)}-v^\top C^\dagger v>0.
\]
\end{lemma}

\begin{proof}[Proof of \cref{lem:phase-two-direction}]
Let $C_A=C_{AA}$ and for
$u\in\R^A$, the vector $v=C(u,0)$ lies in $\range C=T_F$, with
$v_A=C_Au$ and $v^\top C^\dagger v=u^\top C_Au$. So $v$ is balanced once
$z=C_Au$ satisfies $z(A_j)=0$ for all $j$. By
\cref{lem:general-curvature}, $0\preceq C_A\preceq\diag(a_A)$,
$(C_A)_{ii}=a_i(1-a_i)$, $(C_A)_{ij}\le0$, and $a(A)\le d$.

The only difference from \cref{lem:rank-d-phase-two} is that $\delta=C_A\one$
may be nonzero, since for $i\in A$ the row $i$ of $C$ also has entries
$C_{ih}$ with $x_h=1$ for some $h\in H$. Each row of $C$ sums to zero, and its entries
with $x_h=0$ are zero, so
\[
 \delta_i=\sum_{j\in A}C_{ij}=-\sum_{h\in H}C_{ih}\ge0\qquad(i\in A),
\]
where the inequality holds because the off-diagonal entries of $C$ are
nonpositive. Now view $C$ as the Laplacian of a graph with edge weights
$-C_{ij}\ge0$, and combine all elements of $H$ into a single
super-vertex $\ast$, discarding the coordinates with $x_i=0$, which
have no edges. Each $i\in A$ is then joined to $\ast$ by an edge of
weight $-\sum_{h\in H}C_{ih}=\delta_i$, and we get the graph Laplacian
\[
 L=\begin{pmatrix}C_A&-\delta\\-\delta^\top&\one^\top\delta\end{pmatrix}
\]
on $A\cup\{\ast\}$, with $(L(u,0))_A=C_Au$ and
$(u,0)^\top L(u,0)=u^\top C_Au$.

If $\delta\ne0$, then $\diag(L)$ is positive definite, and
\cref{lem:rank-d-laplacian} applied to $L$ on the $m+1$ vertices
$A\cup\{\ast\}$ gives a subspace $U\subseteq\range L$ of dimension at
least $\lceil(m+1)/2\rceil$ such that each $y\in U$ has $\sum_{i} y_i=0$ and satisfies
$y^\top L^\dagger y\le2y^\top\diag(L)^{-1}y$. Since
$q\le m/2<\lceil(m+1)/2\rceil$, some nonzero $y\in U$ satisfies the $q$
equations $y(A_j)=0$. Then $y(A)=0$, and since $y$ sums to zero,
$y_\ast=0$. Hence
\[
 y^\top L^\dagger y\le2\sum_{i\in A}\frac{y_i^2}{a_i(1-a_i)} .
\]
If $\delta=0$, then $C_A$ is itself a graph Laplacian, and
\cref{lem:rank-d-laplacian} applied to $C_A$ gives, as in the proof of
\cref{lem:rank-d-phase-two}, a nonzero $y\in\range C_A$ with the same
properties.

To finish, write $y=Lu'$ and shift $u'$ by a constant so that
$u'_\ast=0$, which is possible since $L\one=0$; then $u'=(u,0)$ for some
$u\in\R^A$. Let $z=y_A=C_Au$, so $z\ne0$ and $z(A_j)=0$ for all $j$, and
$v=C(u,0)$. Then $v$ is balanced, $v_A=z$, and
\[
 v^\top C^\dagger v=u^\top C_Au=u'^\top Lu'=y^\top L^\dagger y
 \le2\sum_{i\in A}\frac{z_i^2}{a_i(1-a_i)} .
\]
Therefore
\[
 3\sum_{i\in A}\frac{v_i^2}{a_i(1-a_i)}-v^\top C^\dagger v
 \ge\sum_{i\in A}\frac{z_i^2}{a_i(1-a_i)}>0 .
 \qedhere
\]
\end{proof}

\begin{proof}[Proof of \cref{lem:general-capped-properties}]
Properties (i) and (ii) were shown above. For (iii), if
$g_1(a,x)<g_2(a,x)$, then $m>12d$ by \cref{lem:correction-cost}; take
$v$ from \cref{lem:phase-one-direction}. Since $\Psi\ge f-g_1$ with
equality at $(a,x)$, \cref{lem:general-move-curvature} gives
$\Psi(a+tv,x+tw)+\Psi(a-tv,x-tw)-2\Psi(a,x)>0$ for small $t>0$.
Otherwise, use $g_2$ and \cref{lem:phase-two-direction} in the same way.
\end{proof}

This completes the proof of \cref{thm:main-stable}.

\section{Polynomial time implementation}\label{cur:section}\label{sec:finite}

We now give a polynomial-time implementation of the continuous rounding argument from Section \ref{sec:continuous}, completing the proof of Theorem \ref{thm:main-stable}.

Recall that we assume independence oracles for the support and constraint matroids $\N$ and $\M$, and
access to $p$ via either a value oracle, or a coefficient oracle.
Let $b$ denote the maximum bit length of the coefficients of $p$.
Our main algorithmic rounding theorem is the following.

\begin{theorem}\label{prop:finite-moves}
Given an initial feasible point $(a^0, x^0) \in \cR$ and an accuracy parameter $\epsilon > 0$, there is an algorithm that returns a basis $B \in \cB(\M)$ satisfying
\[
\log p(\one_B) \ge f(a^0, x^0) - 14d - \epsilon.
\]
The running time is polynomial in $n, b$, and $1/\epsilon$. The algorithm is deterministic given a value oracle for $p$, and succeeds with probability at least $1 - \rho$ (for any $\rho \in (0, 1)$, in time $\operatorname{poly}(\log(1/\rho))$) given a coefficient oracle.
\end{theorem}

In Proposition~\ref{cur:b:optimization} (Appendix~\ref{app:solving-frac}), we show how to efficiently compute an approximately optimal initial feasible point $(a^0, x^0) \in \cR$ satisfying $f(a^0, x^0) \ge \mathrm{REL} - \epsilon/2$. Together with Theorem~\ref{prop:finite-moves} this will imply Theorem \ref{thm:main-stable}.

\subsection{Algorithm Overview}
To prove Theorem~\ref{prop:finite-moves}, we make the local improvements of Section~3 quantitative.
The algorithm maintains a point $(a, x) \in \cR = \{(a, x) \in P(\N) \times P(\M) : a \le x\}$ together with the minimal faces $F \subseteq P(\N)$ and $Q \subseteq P(\M)$ currently containing $a$ and $x$.
At each iteration, we ensure that either $\Psi$ increases by $1/\text{poly}(n,b,1/\epsilon)$ or the point $(a,x)$ reaches a strictly smaller matroid face.
Let $\delta, h = 1/\operatorname{poly}(n, b, 1/\epsilon)$ be the boundary threshold and step size defined in~\eqref{cur:parameters} below.

The algorithm repeats the following three steps, until $x$ is integral:

\bigskip

1. \textbf{Make proportional.} Holding $a$ fixed, apply Lemma~\ref{lem:proportional-exchange} to move $x$ so that $(a, x)$ becomes proportional ($a_i/x_i$ is constant on each component $A_\ell$ of $Q$) without decreasing $f$ or $\Psi$, or violating any previously tight
matroid constraint. Recompute the minimal faces $F,Q$.

    \medskip

    2. \textbf{Boundary fixing.} If some fractional coordinate $i \in A$ has $a_i \le \delta$ or $a_i \ge 1 - \delta$, round $a_i$ to $0$ or $1$ (and adjust $x$ to maintain feasibility and all tight face constraints) via Lemma~\ref{lem:boundary-fix}.
    Restore proportionality via Step~1 if needed, which makes $x_i$ integral.

    \medskip

   3.  \textbf{Directional step.} Using an approximate covariance matrix $\widehat C \approx C_a$, compute a balanced direction $(v, w)$ in the tangent space of the current faces (Lemma~\ref{cur:direction}) and find the maximum feasible step sizes $t_+ \in (0, h]$ and $t_- \in [-h, 0)$ along $\pm(v, w)$. Estimate $\Psi$ within $\sigma$ at the current point and both endpoints, and move to the endpoint with larger estimated $\Psi$.

\paragraph{Overview of the analysis.}
Step~2 guarantees that all active coordinates $i \in A$ satisfy $a_i \in [\delta, 1 - \delta]$
which will allow us to take a finite step of size $h$.
In Section~\ref{cur:reset}, we show that fixing variables in Step 2 incurs negligible loss in the regularized objective $\Psi$.

The key technical part is to show that $\Psi$ increases by $1/\text{poly}(n,b,1/\epsilon)$ at each iteration (or it reaches a smaller face). This is done in Sections \ref{sec:exact-cov-step} and  \ref{sec:comp-step}.
In Section~\ref{sec:exact-cov-step}, we first show this under an idealized setting assuming that the covariance matrix $C_a$ is available exactly.
In Section~\ref{sec:comp-step}, we handle the fact that $C_a$ can only be estimated as  $\widehat C$ up to inverse-polynomial error, whereas the update direction $(v, w)$ must satisfy the tight matroid face equations \emph{exactly}. To handle this, we constrain $v \in T_F$ directly and penalize $\|v - \widehat C u\|_2^2$ suitably to ensure that the gap between $v$ and the true $C_a u$ is small, using the continuity of $E_p$.

It is clear that these  guarantees imply a polynomial running time and the desired approximation bound. We give the formal accounting at the end of Section~\ref{sec:comp-step}.
We now give the details.

\subsection{Continuity and boundary fixing}\label{cur:reset}
We now describe Step 2 of the algorithm.
We first state a continuity bound on $E_p$ and $\Psi$ which will be used repeatedly.
The proof is in Appendix~\ref{cur:b:fields}.

\begin{restatable}
[Continuity]{lemma}{continuity}\label{cur:continuity}
There is a $K = \operatorname{poly}(n, b)$ such that for all points $(a, x), (a', x') \in \cR$,
\begin{equation}\label{cur:modulus}
|E_p(a) - E_p(a')| \le K\sqrt{\|a - a'\|_1} \quad \text{and} \quad
|G(a, x) - G(a', x')| \le K\sqrt{\|a - a'\|_1 + \|x - x'\|_1},
\end{equation}
 where $G$ ranges over  $\{f,\, f - g_1,\, f - g_2,\, \Psi\}$.
\end{restatable}

\noindent {\bf Parameters.}
Fix $K = \operatorname{poly}(n, b)$ from Lemma~\ref{cur:continuity} (with $K \ge 100n^2$). Given $\epsilon \in (0, 1)$, we set the following parameters that will be used in the algorithm, and explain their meaning below.
For clarity of exposition, we have not attempted to optimize these parameters.

\begin{equation}\label{cur:parameters}
\delta := \epsilon^2/K^4, \qquad R := \delta^{-3}, \qquad h := \delta^{12}, \qquad \sigma := \delta^{30}.
\end{equation}
The boundary parameter $\delta = \epsilon^2/K^4$ ensures that $O(n)$ boundary-fixing steps lose at most $O(n K \sqrt{n\delta}) \le \epsilon/4$ in total. $R = \delta^{-3}$ will upper bound the curvature ratio in Lemma~\ref{cur:witness}.
The step size $h = \delta^{12} \ll R^{-3}$ ensures that the second-order Taylor approximation remains accurate over steps of length $h$. Finally, $\sigma$ will be a numerical accuracy parameter, such that the accumulated errors are negligible.

The following lemma shows how to fix $a_i$ to the boundary while preserving all the tight constraints.

\begin{lemma}[Boundary fixing]\label{lem:boundary-fix}
If some $a_i \le \delta$ (resp.\ $a_i \ge 1 - \delta$), we can compute in polynomial time a feasible pair $(a', x') \in \cR$ satisfying $a'_i = 0$ (resp.\ $a'_i = x'_i = 1$), preserving all tight matroid constraints of $(a, x)$, and satisfying $\Psi(a', x') \ge \Psi(a, x) - O(K\sqrt{n\delta})$.
\end{lemma}
\begin{proof}
Using Proposition~\ref{cur:c:decomposition} (Appendix~\ref{cur:c:pairs}), we compute a convex decomposition $(a, x) = \sum_{j=1}^s \lambda_j (\one_{I_j}, \one_{B_j})$ into $s \le 2n+1$ integral feasible pairs with $\lambda_j > 0$, $\sum_j \lambda_j = 1$, and $I_j \subseteq B_j$, where every vertex $(\one_{I_j}, \one_{B_j})$ lies in every face containing $(a, x)$.

If $a_i \le \delta$, we discard all terms with $i \in I_j$ (which have total weight $\sum_{j : i \in I_j} \lambda_j = a_i \le \delta$) and renormalize the remaining weights by $1/(1 - a_i)$ to obtain $(a', x')$ with $a'_i = 0$ and $x'_i = (x_i - a_i)/(1 - a_i)$. Note that once $a'_i = 0$, running the proportional extension of Lemma~\ref{lem:proportional-exchange} necessarily sets $x'_i \in \{0, 1\}$.

Similarly, if $a_i \ge 1 - \delta$, we retain only the terms with $i \in I_j$ (discarding total weight $1 - a_i \le \delta$) and renormalize by $1/a_i$; since $I_j \subseteq B_j$, every surviving term has $i \in I_j \subseteq B_j$, giving $a'_i = x'_i = 1$.

In both cases, renormalizing after discarding at most $\delta$ total weight moves $(a, x)$ in $\ell_1$-norm by at most $4n\delta$, so \eqref{cur:modulus} bounds the loss in regularized objective by $O(K\sqrt{n\delta})$.
\end{proof}

\paragraph{Controlling bit lengths.}
To prevent the rational bit length of $(a, x)$ from growing across iterations, at the end of Step~2 we also round the first $s - 1$ Carath\'eodory weights $\lambda_j$ in the decomposition $(a, x) = \sum_{j=1}^s \lambda_j (\one_{I_j}, \one_{B_j})$ down to integer multiples of $\xi := \sigma^2 / (n^2 K^2)$, and add the residual mass ($< 2n\xi$) to $\lambda_s$. The resulting pair $(a, x)$ has common denominator $1/\xi$, lies in the same minimal faces, and by~\eqref{cur:modulus} loses at most $O(K\sqrt{n^2\xi}) = O(\sigma)$ in $\Psi$.

\subsection{Finite-step quadratic lower bounds}\label{sec:exact-cov-step}
Let $C_a = \Cov_{\mu_a}(\one_I)$ denote the covariance matrix at the current marginal $a \in \relint F$. In Section~3, we used the second-order identity $\nabla^2 E_p(a) = -C_a^\dagger$ on $T_F$ to show that moving infinitesimally along $v = C_a u$ changes $E_p(a)$ at second order by $-(t^2/2) u^\top C_a u$.

To take a \emph{finite} step of size $t$, we cannot simply bound the third derivative of $E_p$ on $P(\N)$ directly, because $\nabla^2 E_p$ blows up near the boundary. Instead, we bound $E_p(a + tC_a u) - E_p(a)$ in the primal distribution space by perturbing the maximum-entropy distribution $\mu_a$ directly, using the following elementary inequality.

\begin{lemma}\label{lem:scalar-entropy-quad}
For $y_i, c_i > 0$, let $H_c(y) = \sum_i y_i \log(c_i / y_i)$. Fix $\eta \in (0, 1)$. For any $t \in \R$ and $\Delta \in \R^m$ satisfying $|t\Delta_i| \le \eta y_i$ for all $i$, there is some fixed $\ell_0 = DH_c(y)[\Delta] \in \R$ such that
\[
H_c(y + t\Delta) \ge H_c(y) + t\ell_0 - \frac{t^2}{2(1 - \eta)} \sum_i (\Delta_i^2/y_i).
\]
\end{lemma}
\begin{proof}
Along the segment $y + st\Delta$ for $s \in [0, 1]$, the condition ensures that each coordinate is at least $(1 - \eta)y_i > 0$. Since $\frac{d^2}{dy_i^2}[y_i \log(c_i / y_i)] = -1/y_i$, this gives that  $\frac{d^2}{ds^2} H_c(y + st\Delta) \ge -\frac{t^2}{1 - \eta} \sum_i (\Delta_i^2/y_i)$ for all $s \in [0, 1]$. Taylor's theorem
gives the claim.
\end{proof}

\begin{lemma}[Finite-step lower bound]\label{lem:finite-entropy-step}
Let $a \in \relint F$. Fix any $u \in \R^n$ and $\eta \in (0, 1)$. There exists some $\ell_a \in \R$ (depending on $a,u$) such that for all $t \in \R$ with $|t| \le \eta / (2d\|u\|_\infty)$, we have
\begin{equation}\label{eq:finite-entropy-lb}
a + tC_a u \in F  \qquad \text{and} \qquad E_p(a + tC_a u) \ge E_p(a) + t\ell_a - \frac{t^2}{2(1 - \eta)} u^\top C_a u.
\end{equation}
\end{lemma}
\begin{proof}
Let $\mu_a$ be the maximum-entropy distribution for $E_p(a)$,  supported on bases $I \in \cB(\N)$ with $\one_I \in F$ and with mean $\E_{\mu_a}[\one_I] = a$. We will construct a new distribution $\mu_t$ by tilting $\mu_a$ in direction $C_a u$. Define
\[
\Delta_I := \mu_a(I)\, u \cdot (\one_I - a) \qquad \text{and let} \qquad \mu_t(I) := \mu_a(I) + t\Delta_I.
\]
Notice that $\sum_I \Delta_I = u \cdot (\E_{\mu_a}[\one_I] - a) = 0$. Moreover, as $\|\one_I - a\|_1 \le 2d$, for $|t| \le \eta / (2d\|u\|_\infty)$ we have that $|t\Delta_I| \le \eta \mu_a(I)$. Thus $\mu_t$ is a valid probability distribution on $F$ with $\mu_t(I) \ge (1 - \eta)\mu_a(I) > 0$. Moreover, its mean is
\[
\E_{I \sim \mu_t}[\one_I] = a + t\E_{I \sim \mu_a}\bigl[\one_I(\one_I - a)^\top\bigr] u = a + t C_a u.
\]
As $\mu_t$ is supported on $F$, we have $a + t C_a u \in F$.

Since $\mu_t$ is a candidate distribution with mean $a + t C_a u$, the optimum distribution determining $E_p(a + t C_a u)$ can only be better, and thus $E_p(a + t C_a u) \ge H_c(\mu_t)$.

Applying Lemma~\ref{lem:scalar-entropy-quad} to $H_c(\mu_a + t\Delta)$ with $\ell_a := DH_c(\mu_a)[\Delta]$ and noting that $\sum_I \Delta_I^2/\mu_a(I) = \E_{I \sim \mu_a}[(u \cdot (\one_I - a))^2] = u^\top C_a u$ yields~\eqref{eq:finite-entropy-lb}.
\end{proof}

Next, we obtain the corresponding finite-step lower bound for the remaining terms $f - g_j - E_p$ along any proportional move $(a + tv, x + tw)$. Recall from Lemma~\ref{lem:general-move-curvature} that at $(a, x)$, the second derivative of $f - g_j - E_p$ along $(v, w)$ is
\begin{equation}\label{cur:correction-curvature}
P_1(v) = \sum_{i \in A} \frac{v_i^2}{a_i} + 12\sum_{i \in A} \frac{v_i^2}{1 - a_i}, \qquad
P_2(v) = 3\sum_{i \in A} \frac{v_i^2}{a_i(1 - a_i)}.
\end{equation}

\begin{lemma}\label{lem:finite-corr-step}
Let $(a,x)\in\mathcal R$ be a proportional pair with
$a_i\in[\delta,1-\delta]$ on $A$. Let $v$ be a balanced direction
with $\|v\|_2\le1$, and let $w$ be its proportional extension.
For each branch $j\in\{1,2\}$, define
$
b_j:=
\left.\frac{d}{dt}
(f-g_j-E_p)(a+tv,x+tw)\right|_{t=0}$.
Then, for every $\eta\in(0,1)$ and every feasible
$t\in\mathbb R$ with $|t|\le\eta\delta$,
\begin{equation}
(f-g_j-E_p)(a+tv,x+tw)-(f-g_j-E_p)(a,x)
\ge t b_j+\frac{t^2P_j(v)}{2(1+\eta)}.
\end{equation}
\end{lemma}

\begin{proof}
Since $\|v\|_2 \le 1$ and $a_i \in [\delta, 1 - \delta]$ for $i \in A$, along the segment $a + sv$ ($|s| \le |t| \le \eta\delta$) we have $|sv_i| \le \eta \min\{a_i, 1 - a_i\}$. Thus each denominator $a_i + sv_i$ and $1 - a_i - sv_i$ in Lemma~\ref{lem:general-move-curvature} increases by at most a factor $1 + \eta$ (writing $1/(a_i(1-a_i)) = 1/a_i + 1/(1-a_i)$), so the second derivative along the line is at least $ P_j(v)/(1+\eta)$. Applying Taylor's theorem now gives the result.
\end{proof}

\subsection{Computing a feasible step with approximate covariance}\label{sec:comp-step}
If we had exact access to $C_a$, we could simply take the exact witness $v = C_a u$ from Lemma~\ref{cur:witness} (which satisfies $P_j(v) - u^\top C_a u \ge 1/R$) and add Lemmas~\ref{lem:finite-entropy-step} and~\ref{lem:finite-corr-step} to obtain \[\Psi(a + tv, x + tw) - \Psi(a, x) \ge t\ell + t^2/128R.\]
Computationally, however, we only have an approximation $\widehat C \approx C_a$ (from Lemma~\ref{cur:oracle}), whereas our step direction $v$ must lie \emph{exactly} in the tangent space $T_F$ and satisfy $v(A_\ell) = 0$ so that tight matroid constraints are preserved.
To handle this, we decouple $v$ and $u$ and constrain $(v, u)$ to lie in the subspace
\begin{equation}\label{cur:direction-space}
v \in T_F, \qquad v(A_\ell) = 0 \quad (1 \le \ell \le q), \qquad u_{[n]\setminus A} = 0,
\end{equation}
and maximize the penalized quadratic form
\begin{equation}\label{cur:penalty}
\mathcal{Q}_j(v, u) := P_j(v) - u^\top \widehat C u - \kappa \|v - \widehat C u\|_2^2.
\end{equation}
Here $\kappa$ will be very large (specified later)
which will force $v$ to be extremely close to $C_a u$. We then bound the gap between $a + tv \in F$ and the ideal point $a + tC_a u \in F$ using the continuity of $E_p$.

\begin{lemma}[Step progress]\label{lem:comp-step-progress}
At a proportional pair $(a, x) \in \cR$ with fractional $x$ and $a_i \in [\delta, 1 - \delta]$ on $A$, one can efficiently find a feasible pair $(a', x') \in \cR$ in the same faces, such that with probability at least $1 - \gamma$ (and deterministically with a value oracle), either $\Psi$ increases by at least $\sigma$ or reaches a strictly smaller matroid face while losing at most $4\sigma$ in $\Psi$.
\end{lemma}
\begin{proof}
First, if $|A| \le 12d$, we select branch $j = 2$ which is exact. Otherwise if $|A| > 12d$, we evaluate $g_1(a, x)$ and $g_2(a, x)$ to within $\sigma/4$ and pick the branch $j \in \{1, 2\}$ with smaller estimate, ensuring
\begin{equation}\label{eq:branch-approx}
(f - g_j)(a, x) \ge \Psi(a, x) - \sigma/2.
\end{equation}
Next, we invoke Lemma~\ref{cur:direction} (Appendix~\ref{cur:b:directions}) to compute  $(v, u)$ in the subspace~\eqref{cur:direction-space} with $\|v\|_2^2 + \|u\|_2^2 \le 1$ satisfying
\begin{equation}\label{cur:certificate}
P_j(v) - u^\top C_a u \ge 1/32R \qquad \text{and} \qquad \|v - C_a u\|_2 \le (\sigma/4Kn)^2.
\end{equation}
Define $w$ by proportional extension, and set $\eta := Rh = \delta^9$. Since $\|v\|_2, \|u\|_2 \le 1$, for all feasible $|t| \le h$ we have $2d\|u\|_\infty |t| \le \eta$ and $|t| \le \eta\delta$. Moreover, by Lemma~\ref{cur:continuity} and~\eqref{cur:certificate}, the entropy difference between the actual point $a + tv \in F$ and the ideal point $a + t C_a u \in F$ is at most
\[
\bigl|E_p(a + tv) - E_p(a + tC_a u)\bigr| \le K\sqrt{|t|\sqrt{n}\|v - C_a u\|_2} \le \sigma/4.
\]
Adding the ideal entropy bound~\eqref{eq:finite-entropy-lb} at $a + tC_a u$ and the correction bound in Lemma \ref{lem:finite-corr-step} along $(a + tv, x + tw)$, and noting that $P_j(v) + u^\top C_a u \le 13/\delta + 1 \le R$ and $\eta = Rh$ imply
\begin{equation}\label{eq:quad-margin-combine}
\frac{P_j(v)}{1 + \eta} - \frac{u^\top C_a u}{1 - \eta} \ge \bigl(P_j(v) - u^\top C_a u\bigr) - 2\eta\bigl(P_j(v) + u^\top C_a u\bigr) \ge \frac{1}{32R} - 2\eta R \ge \frac{1}{64R},
\end{equation}
we obtain (together with~\eqref{eq:branch-approx} and $\Psi \ge f - g_j$) for $\ell := \ell_a + b_j$ and all feasible $t \in [-h, h]$:
\begin{equation}\label{eq:approx-step-lb}
\Psi(a + tv, x + tw) - \Psi(a, x) \ge t\ell + t^2/128R - \sigma.
\end{equation}

Finally, let $t_+ \in (0, h]$ and $t_- \in [-h, 0)$ be the maximum feasible step sizes along $\pm(v, w)$ in $\cR$ (\cref{cur:c:section} describes how these can be computed efficiently), and estimate $\Psi$ within $\sigma$ at $(a, x)$ and at both endpoints $t_+, t_-$ using Lemma~\ref{lem:matroid_prelim}. If either endpoint has estimated gain at least $4\sigma$, we move to it; otherwise, we move to the shortened endpoint ($|t_\pm| < h$) with the larger estimate.

To verify this, let $t_* \in \{t_+, t_-\}$ be the sign with $t_* \ell \ge 0$. If $|t_*| = h$ is a full step, then by~\eqref{eq:approx-step-lb} its exact gain is at least $h^2/128R - \sigma  \ge 10\sigma$, so its estimated gain is at least $8\sigma \ge 4\sigma$ and the first case holds; so any endpoint chosen here has gain at least $4\sigma - 2\sigma = 2\sigma$, giving net gain at least $\sigma$ after bit-length rounding. Otherwise $t_*$ must be a shortened step ($|t_*| < h$) with true gain at least $-\sigma$ by~\eqref{eq:approx-step-lb}. Choosing the shortened endpoint with the larger estimate therefore reaches a strictly smaller matroid face while losing at most $\sigma + 2\sigma + \sigma = 4\sigma$ in $\Psi$.
\end{proof}

\noindent {\bf Finishing up.} We can now finish off the analysis.

\begin{proof}[Proof of Theorem~\ref{prop:finite-moves}]
Starting from $(a^0, x^0) \in \cR$, each iteration of the algorithm either fixes a coordinate via boundary fixing (Lemma~\ref{lem:boundary-fix}), takes a short step that reduces the dimension $\dim F + \dim Q$ of the minimal faces containing $(a, x)$, or takes a full step that increases $\Psi$ by at least $\sigma$ (Lemma~\ref{lem:comp-step-progress}). Since tight matroid constraints are preserved throughout every step (and proportional extension only splits components and never unfixes integral coordinates), both boundary fixing and face-dimension drops can occur at most $2n$ times in total.
By~\eqref{cur:parameters}, the total loss in these steps is at most
\[
2n \cdot O(K\sqrt{n\delta}) + 2n \cdot 4\sigma  \le \epsilon/2.
\]
As $0 \le g(a, x) \le 14d$, and starting point $(a^0,x^0)$ is almost optimum, $\Psi = f - g$ can increase by at most $O(d)$ over the entire run, and hence has at most $O(d/\sigma) = \operatorname{poly}(n, b, 1/\epsilon)$ full steps before the algorithm terminates at a pair $(a, \one_B)$.
\end{proof}

\section{Beyond real stable polynomials}\label{sec:extensions}

We now explore how far our iterative rounding framework extends beyond real stable polynomials
to the broader class of completely log-concave (CLC) polynomials. A polynomial is called completely log-concave (CLC) if each of its iterated derivatives in nonnegative directions is either identically zero or log-concave on the positive orthant~\cite{AOV21, BH20}.

The class of CLC polynomials contains several natural families
beyond real stable polynomials. These include the weighted basis
polynomials of arbitrary matroids, as discussed
above~\cite{AOV21}. Geometric examples include the volume
polynomials $\operatorname{vol}_d(z_1K_1+\cdots+z_nK_n)$
of convex bodies $K_1,\ldots,K_n\subseteq\R^d$, whose
multiaffine parts are also CLC~\cite{BH20}. In particular,
for line segments $K_i=[0,v_i]$, the volume polynomial is
already multiaffine, with coefficients $|\det V_S|$, where
$V_S$ has columns $v_i$ for $i\in S$. Further examples arise
from fractional coefficient powers: if
$p(z)=\sum_{|S|=d}c_Sz^S$ is CLC, then
$p_\alpha(z)=\sum_{S:c_S>0}c_S^\alpha z^S$ is CLC for every
$0\le\alpha\le1$~\cite[Proposition~3.25]{BH20}.
Taking $\alpha=1/2$ in the determinant polynomial
$\det(\sum_i z_i v_i v_i^{\mathsf T})$ recovers the
zonotope volume polynomial above.

We begin by proving Theorem~\ref{thm:matroid-basis} for weighted matroid basis-generating polynomials. Because matroid basis polynomials need not be real stable, the covariance matrix $C$ of their maximum-entropy distribution need not have nonpositive off-diagonal entries, so the graph-Laplacian argument of \cref{lem:general-curvature} and \cref{lem:phase-two-direction} does not apply directly. We get around this by replacing the true maximum-entropy functional $E_p(a)$ in our relaxation with a \emph{marginal-entropy} proxy $\widehat E_p(a)$. This proxy approximates $E_p(a)$ within an additive $d$ term on the logarithmic scale and has an explicit Hessian governed by a block graph Laplacian, allowing our continuous and discrete rounding machinery from Sections~3 and~4 to go through even more simply.

In Section~\ref{sec:clc-discussion}, we consider general homogeneous multiaffine CLC polynomials. Remarkably, almost every component of our framework---including the self-reducible relaxation, the support reduction to $O(d)$ (\cref{lem:phase-one-direction}), and the primal finite-step bounds (Section~4)---relies only on the log-concavity bound $C \preceq \diag(a)$ and therefore extends verbatim to all CLC polynomials. The \emph{only} place where real stability is used is to ensure $C_{ij} \le 0$ ($i \ne j$) in the second-phase direction bound (\cref{lem:phase-two-direction}) once the support has size $O(d)$.

We believe that our approach extends to general CLC polynomials; see Section~\ref{sec:clc-discussion} for further discussion.

\subsection{Matroid basis polynomials}\label{sec:matroid-application}

Let $\N$ be a matroid of rank $d \ge 1$ on $[n]$ with positive rational weights $w_1,\ldots,w_n$, and define the weighted matroid basis polynomial of $\N$ as
\[
 p(z) = p_{\N,w}(z) = \sum_{I\in\cB(\N)} w^I z^I.
\]
Recall that our goal is to find a basis $B$ of a constraint matroid $\M$ of rank $r$ maximizing $p(\one_B)$. Observe that if $r=d$, the problem reduces to finding the maximum weight common basis (with weights given by $\log w_i$).
While $p_{\N,w}$ is completely log-concave, it need not be real stable. In particular, the covariance matrix of its maximum-entropy distribution need not have nonpositive off-diagonal entries, so the Laplacian argument of \cref{lem:general-curvature} is not available. Instead, we consider the following modified relaxation.

\paragraph{The marginal-entropy program.}
Write $\lambda_i = \log w_i$ and define the marginal-entropy proxy
\[
 \widehat E_p(a) = \lambda\cdot a + H_+(a), \qquad \text{where} \qquad H_+(a) = -\sum_{i=1}^n a_i\log a_i.
\]
Over the same feasible region $\cR = \{(a,x) \in P(\N) \times P(\M) : a \le x\}$ as in \eqref{eq:general-relaxation}, we replace the objective $f(a,x)$ by
\begin{equation}\label{eq:matroid-marginal-program}
 \widehat{\mathrm{REL}} = \max_{(a, x)\in\cR} \widehat f(a,x), \qquad \text{where} \qquad \widehat f(a,x) := \widehat E_p(a) + \sum_{i=1}^n a_i\log x_i = \sum_{i=1}^n a_i\log\frac{w_i x_i}{a_i}.
\end{equation}
We show below that $\widehat f$ is concave and a valid relaxation of $\log p(\one_B)$ up to an additive loss of $d$.

\begin{lemma}\label{lem:matroid-marginal-relaxation}
The function $\widehat f$ is concave on $\cR$. Moreover, for every basis $B \in \cB(\M)$ and every $(a,\one_B) \in \cR$,
\[
 \widehat f(a,\one_B) \le \log p(\one_B), \qquad \text{and} \qquad
 \widehat{\mathrm{REL}} \ge \max_{B^*\in\cB(\M)} \log p(\one_{B^*}) - d.
\]
\end{lemma}

\begin{proof}
Each term $a_i\log(x_i/a_i)$ is the perspective of the concave logarithm function and $\lambda\cdot a$ is linear, which proves concavity on $\cR$.

For the first inequality, $a \le \one_B$ implies that $a$ belongs to the base polytope of the restriction $\N|B$ of $\N$ to $B$. Applying Lemma~5.8 and Theorem~5.2 of Anari,
Oveis Gharan, and Vinzant~\cite{AOV21} to
$\N|B$, we obtain a distribution $\mu$ on the bases of
$\N$ contained in $B$, with marginals $a$, such that
${H}(\mu)\ge H_+(a)$.
Since $\E_\mu[\log w^I]=\lambda\cdot a$, Jensen's inequality gives
\[
\begin{aligned}
 \widehat f(a,\one_B)
 &= \lambda\cdot a + H_+(a) \\
 &\le \lambda\cdot a + \hh(\mu)
 = \sum_{I:\,\mu(I)>0} \mu(I)\log\frac{w^I}{\mu(I)}
 \le \log \sum_{I\in\cB(\N):\, I\subseteq B} w^I
 = \log p(\one_B).
\end{aligned}
\]

For the second inequality, let $B^*$ be an optimal basis of $\M$ and consider the Gibbs distribution
\[
 \nu(I) = \frac{w^I}{p(\one_{B^*})} = \frac{w^I}{\OPT}
 \qquad (I\in\cB(\N),\ I\subseteq B^*).
\]
Let $a = \E_{I\sim\nu}[\one_I]$ be its marginal vector. Then $(a,\one_{B^*}) \in \cR$, and the definition of $\nu$ gives \[\hh(\nu) = -\E_\nu[\log\nu(I)] = \log\OPT - \lambda\cdot a.\]
By subadditivity of entropy and the bound $H_-(a) \le \sum_{i=1}^n a_i = d$, we obtain
\[
 \log\OPT
 = \lambda\cdot a + \hh(\nu)
 \le \lambda\cdot a + H_+(a) + H_-(a)
 \le \widehat f(a,\one_{B^*}) + d
 \le \widehat{\mathrm{REL}} + d.
 \qedhere
\]
\end{proof}

Since $\widehat f$ is explicit and concave, evaluating $\widehat f$ and its supporting gradients is easy and together with arguments in Appendix~\ref{app:solving-frac}, a solution within an additive $\epsilon$ of optimum of \eqref{eq:matroid-marginal-program} can be computed in deterministic polynomial time.

\paragraph{The block Laplacian replacing  covariance.}
Observe that $\widehat f(a,x) = \widehat E_p(a) + \sum_i a_i\log x_i$ has the exact same decomposition as $f(a,x) = E_p(a) + \sum_i a_i\log x_i$ in \cref{lem:general-entropy-form}. We now give the counterpart of \cref{lem:general-curvature}, showing that the Hessian $\nabla^2\widehat E_p(a)$ is governed by an explicit block graph Laplacian $L = L(a)$ that satisfies all the local matrix properties required by our rounding algorithm.

\begin{lemma}[Block-Laplacian curvature]\label{lem:matroid-marginal-curvature}
Let $a \in P(\N)$, let $F$ be the minimal face of $P(\N)$ containing $a$, and let $T_F$ be its tangent space. There is an explicit matrix $L = L(a)$ such that
\begin{equation}\label{eq:matroid-marginal-matrix}
 \begin{gathered}
 \range L = T_F, \qquad 0 \preceq L \preceq \diag(a), \qquad L\one = 0, \\
 L_{ij} \le 0 \quad (i\ne j), \qquad L_{ii} \ge a_i(1-a_i), \\
 v^\top \nabla^2\widehat E_p(a) v
 = -\sum_{i:\,a_i>0}\frac{v_i^2}{a_i}
 = -v^\top L^\dagger v \qquad (v\in T_F).
 \end{gathered}
\end{equation}
In particular, $L$ is a graph Laplacian.
\end{lemma}

\begin{proof}
By \cref{lem:rank-d-faces}, the nonfixed coordinates of $F$ are
partitioned into components $T_1,\ldots,T_s$. The tangent equations
are $v(T_j)=0$, together with $v_i=0$ on fixed coordinates, and
$d_j=a(T_j)$ is a positive integer. Define $L$ blockwise by
\[
 L_{T_jT_j}=\diag(a_{T_j})-
               \frac{1}{d_j} a_{T_j}a_{T_j}^{\top},
\]
with zero rows and columns on fixed coordinates. Each block is the
Laplacian of a complete graph with edge weights $a_i a_k/d_j$,
so its range is the zero-sum space on $T_j$. Also
\[
 L_{ii}=a_i(1-a_i/d_j)\ge a_i(1-a_i),\qquad
 L_{T_jT_j}\preceq\diag(a_{T_j}).
\]
The diagonal lower bound holds on fixed coordinates as well, since
there $a_i\in\{0,1\}$. This proves the matrix properties.

Finally, for any $v \in T_F$, define $u \in \R^n$ by setting $u_i = v_i/a_i$ on the fractional coordinates of $F$ and $u_i = 0$ elsewhere. For each block $T_j$, since $v(T_j) = 0$, direct multiplication gives
\[
 (Lu)_{T_j} = L_{T_jT_j} u_{T_j} = v_{T_j} - \frac{v(T_j)}{d_j} a_{T_j} = v_{T_j}.
\]
So $Lu = v$ and thus,
\[
 v^\top L^\dagger v = u^\top L u = u^\top v = \sum_{i:\,a_i>0}\frac{v_i^2}{a_i} = -v^\top \nabla^2\widehat E_p(a) v,
\]
where the last equality follows by differentiating $\widehat E_p(a)$ along $T_F$.
\end{proof}

\paragraph{The rounding.}
We sketch how these facts fit the rounding argument of
\cref{sec:general-rounding}. Use the same regularizer $g$ from \eqref{eq:potentials} and set
$\widehat\Psi=\widehat f-g$. At fixed $a$, replacing $E_p(a)$
by $\widehat E_p(a)$ only changes a constant, so the proportional
extension is unchanged. Along a proportional move, the corrections
have the same curvature as before, while
\eqref{eq:matroid-marginal-matrix} replaces the inverse-covariance
identity. The direction arguments use precisely the
matrix properties in Lemma~\ref{lem:matroid-marginal-curvature}: diagonal domination and the diagonal lower
bound for the first phase, and the Laplacian structure for the
second. They therefore give an improving direction using $L$.

Finally, $0\le g\le14d$, and $g$ vanishes when $x$ is integral.
Starting from an almost optimum solution to
\eqref{eq:matroid-marginal-program}, this gives
\[
 \log p(\one_B)\ge\widehat f(a,\one_B)
 \ge\widehat{\mathrm{REL}}-14d-\varepsilon
 \ge\log\OPT-15d-\varepsilon.
\]

\paragraph{Finite implementation.}
To run the polynomial-time discrete algorithm of Section~4, we only need a finite-step quadratic lower bound for $\widehat E_p$ analogous to \cref{lem:finite-entropy-step}, and a continuity bound analogous to Lemma~4.2. Here, both follow immediately from  calculus.

\begin{lemma}\label{lem:matroid-marginal-step}
Let $a \in \relint F$, $L = L(a)$, and $v = Lu$. If $0 < \eta < 1$, $2d\|u\|_\infty |t| \le \eta$, and $a + tv \in F$, then
\begin{equation}\label{eq:matroid-marginal-step}
 \widehat E_p(a+tv) \ge \widehat E_p(a) + t(\lambda - \log a)\cdot v - \frac{t^2}{2(1-\eta)} u^\top L u.
\end{equation}
\end{lemma}

\begin{proof}
Set $U = \|u\|_\infty$. Since $L$ is a graph Laplacian with $L_{ii} \le a_i$, every coordinate $i$ satisfies
\[
 |v_i| = \Bigl|\sum_{k\ne i} (-L_{ik})(u_i - u_k)\Bigr| \le 2U L_{ii} \le 2U a_i.
\]
Thus $|tv_i|\le\eta a_i$ for all $i$. Along the
segment, these coordinates are at least $(1-\eta)a_i$, so
\cref{lem:scalar-entropy-quad} gives a quadratic loss at most
$(t^2/2(1-\eta))\sum_{i:a_i>0}v_i^2/a_i$.
By \eqref{eq:matroid-marginal-matrix}, this sum is
$v^{\mathsf T}L^\dagger v=u^{\mathsf T}Lu$.
Finally, $v([n])=0$ cancels the constant term in the gradient of $H_+(a)$, giving the stated slope.
\end{proof}

Similarly, the scalar bound $|h_+(s) - h_+(t)| \le 2\sqrt{|s-t|}$ on $[0,1]$ yields the continuity estimate
\begin{equation}\label{eqn:matroid-continuity}
 |\widehat E_p(a) - \widehat E_p(a')| \le n(\|\lambda\|_\infty + 2)\sqrt{\|a - a'\|_1},
\end{equation}
which replaces Lemma~4.2 for boundary fixing and bit-length rounding.

For a finite move, \eqref{eq:matroid-marginal-step} replaces the
entropy estimate in \cref{lem:finite-entropy-step}. The correction estimate of
\cref{lem:finite-corr-step} is unchanged. Since $L$ is known
we can impose $v=Lu$ and the face equations hold exactly. The same
endpoint comparison then gives either a definite improvement or
a smaller face, with the numerical losses controlled by continuity and \eqref{eqn:matroid-continuity}.
This proves Theorem~\ref{thm:matroid-basis}.

\subsection{Towards completely log-concave polynomials}
\label{sec:clc-discussion}

We now consider the maximization problem for general completely log-concave polynomials. Let
\[
 p(z) = \sum_{I\in\cB(\N)} c_I z^I
\]
be a homogeneous multiaffine CLC polynomial of degree $d$ with nonnegative coefficients, where $\N$ is its support matroid. Given a constraint matroid $\M$ of rank $r\geq d$, our goal is to find a basis $B \in \cB(\M)$ maximizing $p(\one_B)$.

Consider the same convex relaxation as in \eqref{eq:general-relaxation}:
\[
 \mathrm{REL} = \max_{(a,x)\in\cR} f(a,x), \qquad
 f(a,x) = \inf_{\theta\in\R^n:\,a^\top\theta\ge 0} \log p(x\circ e^\theta),
\]
where $\cR = \{(a,x) \in P(\N) \times P(\M) : a \le x\}$. Gurvits' capacity machinery~\cite{Gur08}, extended to CLC polynomials by Anari, Oveis Gharan, and Vinzant~\cite{AOV21}, shows that the relaxation $\mathrm{REL}$ already estimates the optimum within an $e^{O(d)}$ factor, but this non-constructive existence bound by itself does not provide an efficient algorithm to find such a basis.

Technically, the only property that may fail for CLC polynomials is that the covariance matrix $C$ is a graph Laplacian, i.e., $C_{ij}$ need not be non-positive for $i\neq j$, which is crucially used in the proof of \cref{lem:phase-two-direction}. Nonetheless, we believe that the iterative rounding framework extends to round this relaxation for all CLC polynomials and gives an $e^{O(d)}$-approximation.

\subsection*{Disclosure of AI Usage}

 The authors had wondered for a while whether rounding techniques inspired by algorithmic discrepancy could be used to bridge the estimation vs.~algorithmic gap for matroid-constrained determinant maximization. The work was completed with the help of
GPT-5.6 Pro and GPT-6 Pro, with substantial human contributions.

This paper arose from two independent lines of work, one by
Wenzheng Li and the other by the remaining three authors, both with substantial AI usage.
After meeting at the Carg\`ese Workshop on Combinatorial Optimization and recognizing the overlap in their work, they decided to combine their results into this paper.

GPT-6 Pro was used to generate the initial drafts. The authors carefully verified and digested all the mathematical claims, proofs and ideas over several weeks, and then rewrote the whole paper to simplify, highlight the key ideas and make it readable. They take full responsibility for the content.

\phantomsection
\addcontentsline{toc}{section}{References}
\bibliographystyle{alpha}
\bibliography{references}
\appendix
\crefalias{section}{appendix}
\crefalias{subsection}{appendix}
\crefname{appendix}{Appendix}{Appendices}
\Crefname{appendix}{Appendix}{Appendices}
\section{Missing proofs for \texorpdfstring{\cref{sec:rank-d}}{Section 2}}\label{app:rank-d-basic}

\subsection{Proof of Lemma \ref{lem:rank-d-entropy-form}}
\label{app:a-dual}
\rankdentropyform*

\noindent {\bf Remark:} The proof below uses only that $p(z_1,\ldots,z_n)=\sum_{S:|S|=d} c_S z^S$ is homogeneous with nonnegative
coefficients.

\begin{proof}
It is sufficient to prove the entropy duality
\begin{equation}\label{eq:rank-d-entropy-duality}
 \max_{\mu: \E_{\mu}[\one_S]=x}\sum_{S\in \cB(\N)}\mu(S)\log\frac{c_S}{\mu(S)}
 =\inf_{\theta\in\R^n}\bigl\{\log p(e^\theta)-\theta\cdot x\bigr\},
\end{equation}
where the maximum is over distributions $\mu$ on the sets with $c_S>0$ and
mean $x$.

For $\theta\in\R^n$, define the Gibbs distribution, $\nu_{\theta}(S)\propto c_S e^{\theta(S)}$, so that
$\nu_\theta(S)=c_Se^{\theta(S)}/p(e^\theta)$.
For any distribution $\mu$ with mean $x$, we have
\[
 \sum_S\mu(S)\theta(S)
 =\sum_i\theta_i\sum_{S\ni i}\mu(S)
 =\theta\cdot x.
\]
The sum on the left side of \eqref{eq:rank-d-entropy-duality} can be written as
\begin{align*}
 \sum_S\mu(S)\log\frac{c_S}{\mu(S)}
 &=\sum_S\mu(S)\log
   \frac{p(e^\theta)\nu_\theta(S)}
        {e^{\theta(S)}\mu(S)}\\
        &= \sum_{S}\mu(S)\log p(e^{\theta}) -\sum_{S}\mu(S) \theta(S) + \sum_{S}\mu(S)\log \frac{\nu_{\theta}(S)}{\mu(S)}\\
 &=\log p(e^\theta)-\theta\cdot x
   +\sum_S\mu(S)\log\frac{\nu_\theta(S)}{\mu(S)}\\
 &=\log p(e^\theta)-\theta\cdot x
   -\KL(\mu\|\nu_\theta) \le \log p(e^\theta)-\theta\cdot x.
\end{align*}
where $\KL$ denotes the KL divergence and the inequality in the last step uses that  $\KL(\mu\|\nu_\theta)\geq 0$.
Taking the maximum over $\mu$ and the infimum over $\theta$
proves weak duality.

Now, we show the other inequality. Suppose now that $x\in P(\N)$. Let $F$ be the smallest face of $P(\N)$
containing $x$, and set
\[
 \mathcal S_F=\{S\in\cB(\N):\one_S\in F\},
 \qquad
 p_F(z)=\sum_{S\in\mathcal S_F}c_Sz^S.
\]
Every distribution with mean $x$ is supported on $\mathcal S_F$.
By compactness, the entropy objective has a
maximizer $\mu^*$ and it is positive on every set in $\mathcal S_F$.

The first-order conditions under the equality constraints
\[
 \sum_{S\in\mathcal S_F}\mu(S)=1,
 \qquad
 \sum_{S\in\mathcal S_F}\mu(S)\one_S=x
\]
therefore give $\alpha\in\R$ and $\theta^*\in\R^n$ such that
\[
 \log\frac{c_S}{\mu^*(S)}-1
 =\alpha-\theta^*(S)
 \qquad(S\in\mathcal S_F).
\]
Normalizing yields
$
 \mu^*(S)=c_Se^{\theta^*(S)}/p_F(e^{\theta^*})
$ for all $S\in\mathcal S_F$, and thus it follows that
\[
 \sum_S\mu^*(S)\log\frac{c_S}{\mu^*(S)}
 =\log p_F(e^{\theta^*})-\theta^*\cdot x
\]
showing strong duality.
\end{proof}

\subsection{The example in \texorpdfstring{\cref{sec:rank-d}}{Section 2}}\label{app:rank-d-example}
Let $v_1=v_2=e_1$, $v_3=e_2$, $v_4=e_3$ in $\R^3$, let $\M$ be the
uniform matroid of rank $3$ on $\{1,2,3,4\}$, and let
$x=(1,1,\frac12,\frac12)\in P(\M)$. Then
\begin{align} \det\Bigl(\sum_ix_ie^{\theta_i}v_iv_i^\top\Bigr)
=\tfrac14\bigl(e^{\theta_1}+e^{\theta_2}\bigr)e^{\theta_3+\theta_4}.
\label{app:det-ex}
\end{align}
For $f$, take $\theta=(s/2,s/2,-s,-s)$ with $s>0$. Then
$x^\top\theta=0$, and the determinant above equals $\exp (-3s/2)/2 \to0$ as
$s\to\infty$, so $f(x)=-\infty$. This also follows from
\cref{lem:rank-d-entropy-form}: the bases of $\N$ are $\{1,3,4\}$ and
$\{2,3,4\}$, so every point of $P(\N)$ has $x_3=x_4=1$, and
$x\notin P(\N)$.

For $f^{old}$, the bases of $\M$ are all $3$-subsets of
$\{1,2,3,4\}$ and we have the stronger condition $\theta(B)\geq 0$. Using $e^{\theta_1}+e^{\theta_2}\ge2e^{(\theta_1+\theta_2)/2}$ in \eqref{app:det-ex},
every such $\theta$ satisfies
\[
\log\det\Bigl(\sum_ix_ie^{\theta_i}v_iv_i^\top\Bigr)
 \ge\log\tfrac12+\tfrac12\bigl(\theta(\{1,3,4\})+\theta(\{2,3,4\})\bigr)
 \ge\log (1/2) .
\]
Equality holds at $\theta=0$, so $f^{old}(x)=\log (1/2)$.

\subsection{Proof of \cref{lem:rank-d-entropy}}\label{app:rank-d-entropy}
\entropycurv*

\begin{proof}
We apply the following lemma to relate the Hessian of $f$ to Hessian of its conjugate dual (Exercise 3.40~\cite{BV04}, Theorem 26.5~\cite{Rockafellar1970}) .

\begin{lemma}[Hessian of the dual]\label{lem:convex_conjugate}
Let $h:\R^n\to\R$ be twice continuously differentiable and convex.
Suppose there is a subspace $T$ such that $
 \range\nabla^2h(\theta)$ is $T$
 \text{for every } $\theta\in\R^n.$
Define the negative convex conjugate
\[
 h^\star(y)
 :=\inf_{\theta\in\R^n}\{h(\theta)-y^\top\theta\}.
\]
Suppose the infimum defining $h^\star(x)$ is attained at
$\theta^\star$, and set $H=\nabla^2h(\theta^\star)$.
Then $h^\star$ is finite and twice continuously differentiable
near $x$ within $x+T$, and
\begin{enumerate}
 \item $\nabla h(\theta^\star)=x$;
 \item for every $v\in T$,
 \[
  v^\top\nabla h^\star(x)=-v^\top\theta^\star;
 \]
 \item for every $v\in T$,
 \[
  v^\top\nabla^2h^\star(x)v=-v^\top H^\dagger v.
 \]
\end{enumerate}
All derivatives of $h^\star$ are taken along $x+T$.
\end{lemma}

Given $x$ on minimal face $F$ of $P(\N)$, recall
$ p_F(z)=\sum_{S:\,\one_S\in F}c_Sz^S$.
We apply \cref{lem:convex_conjugate} on the function
 \[
 h(\theta)=\log p_F(e^\theta).
\]
For ease of notation, all sums below are restricted to sets $S$ with $\one_S\in F$. From~\cref{lem:rank-d-entropy-form}, there is $\theta^\star$ such that for each $\one_S\in F$,
\[
 \mu_x(S)=\frac{c_Se^{\theta^\star(S)}}{p_F(e^{\theta^\star})},
\]
and $\E_{\mu_x}[1_S]=x$.

Differentiating $h$, we obtain
\[
 \frac{\partial h}{\partial\theta_i}(\theta^\star)
 =\frac{\sum_{S\ni i}c_Se^{\theta^\star(S)}}
        {p_F(e^{\theta^\star})}
 =\sum_{S\ni i}\mu_x(S)
 =x_i.
\]
Differentiating once more, the quotient rule gives
\begin{align*}
 \frac{\partial^2h}
 {\partial\theta_j\,\partial\theta_i}(\theta^\star)
 &=\sum_{S\ni i,j}\mu_x(S)
   -\left(\sum_{S\ni i}\mu_x(S)\right)
    \left(\sum_{S\ni j}\mu_x(S)\right)\\
 &=\E_{\mu_x}\!\left[
   \mathbf1_{\{i\in S\}}\mathbf1_{\{j\in S\}}\right]-x_ix_j=:C_{ij}.
\end{align*}
Thus $\nabla h(\theta^\star)=x$ and
 $\nabla^2h(\theta^\star)=C$, and for every $u\in\R^n$,
\[
 u^\top Cu=\Var_{\mu_x}(u\cdot\one_S).
\]
Since $\mu_x$ is positive on every supported set in $F$, this
variance vanishes exactly when $u\cdot\one_S$ is constant on
those sets, or equivalently, when $u\in T_F^\perp$.
Hence
\[
 \ker C=T_F^\perp,
 \qquad
 \range C=T_F.
\]

From~\cref{lem:rank-d-entropy-form},
\[
 f(y)=h^\star(y)+\sum_i y_i\log y_i
 \qquad(y\in\relint F).
\]
Applying Lemma~\ref{lem:convex_conjugate} with $T=T_F$,
for every $v\in T_F$ we obtain
\begin{align*}
 v^\top\nabla^2f(x)v
 =v^\top\nabla^2h^\star(x)v
   +\sum_{i:x_i>0}\frac{v_i^2}{x_i}=-v^\top\bigl(\nabla^2h(\theta^\star)\bigr)^\dagger v
   +\sum_{i:x_i>0}\frac{v_i^2}{x_i}=-v^\top C^\dagger v
   +\sum_{i:x_i>0}\frac{v_i^2}{x_i}.
\end{align*}
proving (i).

For (ii), observe that
since $C$ is the covariance of indicators with mean $x$,
\[
 C\succeq0,
 \qquad
 C_{ii}=x_i(1-x_i).
\]
Every supported set has size $d$, so
$C\one=0$.

To prove the inequality $C_{ij}\leq 0$ for $i\neq j$, we notice that $$C_{ij}=\E_{\mu_x}[\one_{\{i\in S\}}\one_{\{j\in S\}}]-\E_{\mu_x}[\one_{\{i\in S\}}]\E_{\mu_x}[\one_{\{j\in S\}}]\leq 0 $$ that is exactly the negative correlation implied by Rayleigh's inequality~\cite{BBL09}.

For the last property, $C\preceq \diag(x)$, we use concavity of the function $\log p_F(z)$ in $z$. Setting $z_i=e^{\theta_i}$ and applying chain-rule and using gradient and Hessian of $h$, we obtain for each $i\neq j$,

\begin{align*}
    \frac{\partial z_i}{\partial \theta_i}&= z_i \\
    \frac{\partial h(\theta)}{\partial \theta_i}&=z_i \frac{\partial \log p_F(z)}{\partial z_i}\\
     \frac{\partial^2 h(\theta)}{\partial \theta_i^2}&=\frac{\partial z_i}{\partial \theta_i} \frac{\partial \log p_F(z)}{\partial z_i}+ z_i \frac{\partial \frac{\partial \log p_F(z)}{\partial z_i}}{\partial \theta_i}\\
     &=z_i \frac{\partial \log p_F(z)}{\partial z_i}+ z_i^2 \frac{\partial^2 \log p_F(z)}{\partial z_i^2}\\
     &=  \frac{\partial h(\theta)}{\partial \theta_i}+ z_i^2 \frac{\partial^2 \log p_F(z)}{\partial z_i^2}\\
     \frac{\partial^2 h(\theta)}{\partial \theta_i \partial \theta_j}&=\frac{\partial z_i}{\partial \theta_j} \frac{\partial \log p_F(z)}{\partial z_i}+ z_i z_j \frac{\partial^2 \log p_F(z)}{\partial z_i \partial z_j}\\
     &=  z_i z_j \frac{\partial^2 \log p_F(z)}{\partial z_i\partial z_j}
\end{align*}
where the first term in the last equality vanishes.
Evaluating these identities at $z^\star=e^{\theta^\star}$, using $\nabla h(\theta^*)=x$ and $\nabla^2 h(\theta^*)=C$, writing the  above second derivatives in a matrix form, we get
\begin{align*}
    C= \diag(x)+ \diag(z^\star) \nabla^2 \log p_F(z^\star) \diag(z^\star)
\end{align*}
But $\nabla^2 \log p_F(z^\star)\preceq 0$ since the function is concave. Thus we get $C\preceq \diag(x)$ as required.
\end{proof}

\subsection{Bounds on the Regularizer}\label{app:rank-d-correction-cost}

\regularizerkdbound*

\begin{proof}
Write $h_+(t)=-t\log t$ and $h_-(t)=-(1-t)\log(1-t)$.
For $0\le t\le1$, we have $0\le h_-(t)\le t$. Since $x([n])=d$,
this gives $0\le H_-(x)\le d$.

For the second bound, using $h_-(t)\ge t(1-t)$ for $0<t<1$, gives
\[
 2h_+(t)-9h_-(t) \le 2t\log(1/t)-9t(1-t)<1/6,\]
where the second inequality follows by simple calculus.
Summing over the $m$ fractional coordinates
proves the second inequality in \eqref{eq:rank-d-correction-bounds}.

Clearly, $h_+$ and $h_-$ both vanish at zero and one. Since
\[
 g_2(x)-g_1(x)=2H_+(x)-9H_-(x)-2d\le m/6-2d,
\]
strict positivity of this difference implies $m>12d$.

Finally, the Hessian formulas follow by summing the identities
$h_+''(t)=-1/t$ and $h_-''(t)=-1/(1-t)$
over the coordinates $i\in A$.
\end{proof}

\subsection{Tangent spaces of matroid faces}\label{app:rank-d-faces}

\matroidtangent*
\begin{proof}
Delete the elements with $x_i = 0$ and contract those with $x_i = 1$. This leads to a matroid on $A$. Let $r$ denote its rank function. By~\cite[Corollary~40.2d]{Sch03}, $v \in T_Q$ iff $v(U) = 0$ for every tight set $U \subseteq A$  with $x(U) = r(U)$.

By submodularity of $r$, tight sets are closed under intersection and union. Choose a maximal chain of tight sets $\varnothing = S_0 \subsetneq S_1 \subsetneq \cdots \subsetneq S_q = A$ and put $A_j := S_j \setminus S_{j-1}$. Maximality of the chain implies that every tight set $U$ is a union of blocks $A_j$, so $v \in T_Q$ iff $v(A_j) = 0$ for all $j$. Since $x(A_j) = r(S_j) - r(S_{j-1})$ is an integer and $0 < x_i < 1$ for each $i\in A$, each $|A_j| \ge 2$ and $q \le |A|/2$.
\end{proof}

\section{Missing proofs for Section~\ref{sec:continuous}}\label{app:general-basic}

\entropyform*
\begin{proof}
Observe that, $h(a)=E_p(a)+\sum_ia_i\log a_i$ is
the objective considered in \cref{lem:rank-d-entropy} (with $a=x$). Observing that the proof of  \cref{lem:rank-d-entropy} applies more generally for a stable polynomial as well, we obtain from \eqref{eq:rank-d-curvature} that, for $v\in T_F$,
\[
 v^\top\nabla^2E_p(a)v+\sum_{i:a_i>0}\frac{v_i^2}{a_i}
 =-v^\top C^\dagger v+\sum_{i:a_i>0}\frac{v_i^2}{a_i},
\]
since the Hessian of $\sum_ia_i\log a_i$ is $\diag(1/a_i)$. Canceling the identical terms on both sides proves the lemma. The other implications also follow identically.
\end{proof}

\correctioncost*
\begin{proof}
Write $c_\pm(a,x)=h_\pm(a)-xh_\pm(a/x)$ for the terms of $H_\pm$. Since
$h_\pm$ is concave with $h_\pm(0)=0$, we have
$h_\pm(a)\ge xh_\pm(a/x)$ for $0\le a\le x\le1$, so $c_\pm\ge0$.
Moreover $c_-(a,x)\le h_-(a)\le a$, and summing gives
$0\le H_-(a,x)\le\sum_ia_i=d$. If $x_i\in\{0,1\}$, then
$c_\pm(a_i,x_i)=0$; in particular both entropy terms $H_+$ and $H_-$ vanish when $x$ is
integral, and only fractional coordinates contribute.

For a fractional coordinate, write $a=a_i$ and $x=x_i$. The function
$\gamma(t)=h_-(t)+t^2/2$ is concave with $\gamma(0)=0$, since
$h_-''(t)=-1/(1-t)\le-1$. Hence $\gamma(a)\ge x\gamma(a/x)$, which gives
\[
 c_-(a,x)\ge a^2(1-x)/2x.
\]
Since $c_+(a,x)=-a\log x$, we obtain
\[
 2c_+(a,x)-9c_-(a,x)
 \le2a\log(1/x)-\frac{9a^2(1-x)}{2x}
 \le\frac{2x\log^2(1/x)}{9(1-x)}<\frac16.
\]
The middle inequality maximizes a quadratic in $a$. For the last one,
put $u=\log(1/x)$ and use $u^2/(e^u-1)\le ue^{-u/2}\le2/e$ and
$4/(9e)<1/6$. Summing over the $m$ fractional coordinates gives
$2H_+-9H_-\le m/6$. Finally,
\[
 g_2(a,x)-g_1(a,x)=2H_+(a,x)-9H_-(a,x)-2d\le m/6-2d,
\]
so strict positivity of this difference implies $m>12d$.
\end{proof}

\section{Numerical implementation}\label{cur:b:appendix}
Here, we prove the continuity, dual weight-fitting, covariance estimation, and direction-finding bounds used in Section~\ref{cur:section}, and conclude with the running-time and initialization arguments.

\subsection{Bounded weights and continuity}\label{cur:b:fields}
Given $a \in P(\N)$, let $\varphi_a(\theta) = \log p(e^\theta) - a \cdot \theta$. By entropy duality we have that $E_p(a) = \inf_\theta \varphi_a(\theta)$. Although this infimum may not be attained when $a$ lies on the boundary of $P(\N)$, the bounded-dual theorem of Straszak and Vishnoi \cite[Theorem~7]{SV19} guarantees that for every point $a \in P(\N)$ and accuracy parameter $\zeta>0$, there exists a nearly optimal dual vector $\theta \in \R^n$ satisfying $\varphi_a(\theta) \le E_p(a) + \zeta$ and
\begin{equation}\label{cur:b:bounded-field}
 \|\theta\|_2 \le O\!\left(n^{3/2}(b + n + \log(n/\zeta))\right).
\end{equation}
We can use this to show the continuity bound.

\continuity*

\begin{proof}
For $a, a' \in P(\N)$ with $\Delta := \|a - a'\|_1 \in (0, 1]$, let $\theta$ be the vector from \eqref{cur:b:bounded-field} for $a$ with $\zeta = \Delta$. By weak duality at $a'$, we have $E_p(a') \le \varphi_{a'}(\theta) = \varphi_a(\theta) + (a - a') \cdot \theta$. Applying Cauchy--Schwarz and interchanging $a$ and $a'$ gives
\begin{equation}\label{cur:b:continuity}
 |E_p(a) - E_p(a')|
 \le \zeta + O\!\left(n^{3/2}(b + n + \log(n/\zeta))\right)\|a - a'\|_2.
\end{equation}
As $\|a - a'\|_2 \le \Delta$ and $\Delta \log(n/\Delta) \le O(\sqrt{\Delta}n)$ trivially for $\Delta \in (0, n]$, this gives the desired bound.

Next, recall from Section~\ref{sec:continuous} that $H_\pm(a, x) = \sum_{i=1}^n c_\pm(a_i, x_i)$, where $c_\pm(a, x) = h_\pm(a) - x h_\pm(a/x)$ for $0 \le a \le x \le 1$. By the scalar entropy continuity bound $|h_\pm(s) - h_\pm(t)| \le 2\sqrt{|s - t|}$ \cite[Eq.~(17.27)]{CT06}, for any $x \ge x' > 0$ with $\Delta := |a - a'| + |x - x'|$, using $|a/x - a'/x'| \le \Delta/x$ and $0 \le h_\pm \le 1$ gives
\[
 |c_\pm(a, x) - c_\pm(a', x')|
 \le 2\sqrt{\Delta} + |x - x'| + 2x'(\Delta/x)^{1/2}
 \le 5\sqrt{\Delta}.
\]
The boundary case $x' = 0$ follows by continuity. Summing over coordinates and applying Cauchy--Schwarz ($\sum_i \sqrt{\Delta_i} \le \sqrt{n\sum_i \Delta_i}$) gives the corresponding bounds for $H_\pm$. Combined with the entropy bound, these prove \eqref{cur:modulus} for $f$, $f - g_j$, and $\Psi = \max_j(f - g_j)$.
\end{proof}

\subsection{Fitting dual weights and estimating entropy and covariance}\label{cur:b:sampling}
For positive weights $z \in \R_{>0}^n$, let $\mu_z(I) = c_I z^I / p(z)$ denote the induced Gibbs distribution over bases $I \in \cB(\N)$, and let $C_z = \Cov_{\mu_z}(\one_I)$ be its covariance matrix. Recall that $C_a$ denotes the covariance of the exact maximum-entropy distribution $\mu_a$ with marginal $a$.

To estimate $E_p(a)$ and $C_a$ at a given marginal $a \in P(\N)$, we first need a subroutine that evaluates the partition function $\log p(z)$, the coordinate marginals $\mu_z(i) = \Pr_{I \sim \mu_z}[i \in I]$, and the covariance $C_z$ at any fixed weight vector $z > 0$. We show the following claim for both oracle models.

\begin{lemma}\label{lem:eval-fixed-z}
Given positive rational weights $z \in \R^n$ of polynomial bit length and $\tau, \gamma' \in (0, 1)$, we can compute approximations to $\log p(z)$, the marginals $\E_{\mu_z}[\one_I]$, and the covariance $C_z$ to accuracy $\tau$ in time $\operatorname{poly}(n, b, 1/\tau, \log(1/\gamma'))$, deterministically with a value oracle and with probability at least $1 - \gamma'$ with a coefficient oracle.
\end{lemma}
\begin{proof}
We first consider the value oracle.
Since $p(z)$ is multiaffine, it is linear in each coordinate $z_i$. Let $z^{(i)}$ denote $z$ with (only) coordinate $i$ halved, i.e.,~$z^{(i)}_i = z_i/2$. We have the exact identity $z_i\partial_i p(z) = 2[p(z) - p(z^{(i)})]$, which gives the coordinate marginal in two value queries:
\[
 \mu_z(i) = \frac{z_i\partial_i p(z)}{p(z)} = 2\Bigl(1 - \frac{p(z^{(i)})}{p(z)}\Bigr).
\]
Applying this identity across two coordinates $i, j$ simultaneously gives the pairwise marginal $\mu_z(i, j) = (z_i z_j \partial_i\partial_j p(z))/p(z)$ in four value queries, and hence determines the covariance $(C_z)_{ij} = \mu_z(i, j) - \mu_z(i)\mu_z(j)$ in $O(n^2)$ queries.

\medskip
We now consider the coefficient oracle.
Since positive rescaling and conditioning preserve real stability, the down-up Markov chain on $\cB(\N)$ mixes to within total-variation distance $\upsilon$ of $\mu_z$ in $O(d\log(d/\upsilon))$ steps \cite[Theorem~1]{ALO21}, using at most $n$ coefficient queries per step, and initialized at any basis of $\N$ found via the greedy algorithm. By standard Chernoff bounds, averaging $\operatorname{poly}(n, 1/\tau, \log(1/\gamma'))$ independent runs estimates all marginals $\mu_z(i)$ and covariances $(C_z)_{ij}$ to entrywise accuracy $O(\tau/n)$, yielding an empirical covariance matrix $\widehat C_z \succeq 0$ satisfying $\|\widehat C_z - C_z\|_{\rm op} \le \tau$.

To estimate $\log p(z)$, we use Jerrum--Valiant--Vazirani self-reduction \cite{JVV86}. In each step $j = 1, \dots, n$, we estimate the marginal probability of coordinate $j$ in the current conditioned polynomial within $O(\tau/n)$ and fix $z_j$ to its more likely value in $\{0, 1\}$, which has true conditional probability $q_j \ge 3/8$.
After $n$ steps we reach a single supported basis $I_* \in \cB(\N)$ satisfying
$\mu_z(I_*)=c_{I_*}z^{I_*}/p(z)
= \prod_{j=1}^n q_j$. Taking logarithms yields
\[
 \log p(z) = \log(c_{I_*}z^{I_*}) - \sum_{j=1}^n \log q_j
\]
within additive error $\tau$ (using that $\hat{q}_j \ge 3/8$ and hence bounded away from zero). Total success probability is clearly at least $1 - \gamma'$.
\end{proof}

Using Lemma~\ref{lem:eval-fixed-z}, we now show how to fit the dual weights $z$ for any marginal $a \in P(\N)$ and transfer the resulting estimates from $\mu_z$ to the true maximum-entropy distribution $\mu_a$.

\begin{lemma}\label{cur:oracle}
Given rational $a \in P(\N)$ and $\eta, \gamma \in (0, 1)$, a procedure returns rational estimates $\widehat E$, $\widehat C \succeq 0$ and positive rational weights $z \in \R^n$, or reports failure, in time $\operatorname{poly}(n, b, 1/\eta, \log(1/\gamma))$. With probability at least $1 - \gamma$ (and deterministically with a value oracle), it succeeds and satisfies
\[
 |\widehat E - E_p(a)| \le \eta, \qquad \|\widehat C - C_a\|_{\rm op} \le \eta, \qquad \text{ and } \varphi_a(\log z) \le E_p(a) + \eta.
\]
\end{lemma}
\begin{proof}
Set the target dual gap to $\tau = (\eta / (100n))^2$. We first find weights $z$ with $\varphi_a(\log z) \le E_p(a) + \tau$, and then relate the moments of $\mu_z$ to those of $\mu_a$.

\medskip
\noindent\textbf{Fitting the dual weights.}
By \eqref{cur:b:bounded-field}, the Euclidean ball $B_R$ of radius $R = \operatorname{poly}(n, b, \log(1/\tau))$ contains a vector $\theta^*$ satisfying $\varphi_a(\theta^*) \le E_p(a) + \tau/10$. On $\R^n$, the gradient and Hessian of the convex function $\varphi_a(\theta) = \log p(e^\theta) - a \cdot \theta$ are
\[
 \nabla\varphi_a(\theta) = \E_{\mu_{e^\theta}}[\one_I] - a \qquad \text{and} \qquad 0 \preceq \nabla^2\varphi_a(\theta) = C_{e^\theta} \preceq \diag(\E_{\mu_{e^\theta}}[\one_I]) \preceq I,
\]
where $C_{e^\theta} \preceq \diag(\E[\one_I])$ holds by log-concavity of $p$ on $\R_{>0}^n$. Because $\varphi_a$ is $1$-smooth on $B_R$, running projected gradient descent on $B_R$ for $N = \operatorname{poly}(R, 1/\tau)$ iterations \cite[Lemma~3.6]{Bub15}---calling Lemma~\ref{lem:eval-fixed-z} at each step to approximate the gradient $\E_{\mu_{e^\theta}}[\one_I] - a$ within $\tau/(10R)$ and rounding $z \approx e^\theta$ to polynomial precision---produces rational weights $z > 0$ satisfying $\varphi_a(\log z) \le E_p(a) + \tau$.

\medskip
\noindent\textbf{Entropy and covariance estimates for $\mu_a$.}
At the final weights $z$, we call Lemma~\ref{lem:eval-fixed-z} to obtain estimates $\widehat{\log p}(z)$ and $\widehat C_z \succeq 0$ accurate to within $\tau$, and set $\widehat E := \widehat{\log p}(z) - a \cdot \log z$. Since $E_p(a) \le \varphi_a(\log z) \le E_p(a) + \tau$, we immediately have $|\widehat E - E_p(a)| \le 2\tau \le \eta$.

To show that $\widehat C_z$ is also close to the true covariance $C_a = \Cov_{\mu_a}(\one_I)$, recall from the KL-divergence identity in Appendix~\ref{app:a-dual} that the dual gap equals the relative entropy between $\mu_a$ and $\mu_z$:
\begin{equation}\label{cur:b:relative-entropy}
 D_{\rm KL}(\mu_a \,\|\, \mu_z) = \varphi_a(\log z) - E_p(a) \le \tau.
\end{equation}
By Pinsker's inequality, the total-variation distance between $\mu_a,\mu_z$ is at most $s := \sqrt{\frac{1}{2}D_{\rm KL}(\mu_a \,\|\, \mu_z)} \le \sqrt{\tau/2}$. As $\one_{\{i \in I\}} \in \{0, 1\}$, each coordinate mean and pairwise moment under $\mu_a$ and $\mu_z$ differs by at most $s$, and hence each entry of $C_z - C_a$ has magnitude at most $3s$. Thus,
\[
 \|C_z - C_a\|_{\rm op} \le 3ns \le 3n\sqrt{\tau/2}.
\]
Combining this with the estimation error $\|\widehat C_z - C_z\|_{\rm op} \le 3\tau$ from Lemma~\ref{lem:eval-fixed-z} gives $\|\widehat C_z - C_a\|_{\rm op} \le 3n\sqrt{\tau/2} + 3\tau \le \eta$. Allocating failure probability $\gamma /(N + 1)$ to each of the $N+1$ calls to Lemma~\ref{lem:eval-fixed-z} yields overall success probability at least $1 - \gamma$.
\end{proof}

\subsection{Quantitative direction bounds}\label{cur:b:directions}
We now make the existential direction bounds of \cref{lem:phase-one-direction,lem:phase-two-direction} quantitative when $a_i \in [\delta, 1 - \delta]$ on $A$. Recall that the case $j = 2$ is always available when $x$ is fractional, while $j = 1$ requires $|A| \ge 12d$, and that for any $u$ supported on $A$ and $v = C_a u$,
\begin{equation}\label{eq:active-extension}
 v_A = (C_a)_{AA}u_A, \qquad
 v^\top C_a^\dagger v = u^\top C_a u = u_A^\top(C_a)_{AA}u_A.
\end{equation}

\begin{lemma}[A bounded exact direction]\label{cur:witness}
If $a_i \in [\delta, 1 - \delta]$ for $i \in A$ and $j \in \{1, 2\}$ is an available branch, there is a balanced direction $v = C_a u$ satisfying
\[
 u_{[n]\setminus A} = 0, \qquad
 \|v\|_2^2 + \|u\|_2^2 = 1, \qquad
 P_j(v) - u^\top C_a u \ge 1/R,
\]
where $P_j$ is defined in \eqref{cur:correction-curvature} and $R = \delta^{-3}$ as in \eqref{cur:parameters}.
\end{lemma}
\begin{proof}
In the proofs of \cref{lem:phase-one-direction,lem:phase-two-direction}, we constructed a nonzero vector $z = v_A$ satisfying $z(A_\ell) = 0$ for all $\ell$ (so $v = C_a u \in \range C_a = T_F$ is balanced) and $P_j(v) - u^\top C_a u > 0$. We bound the norm $\|v\|_2^2 + \|u\|_2^2$ prior to normalization in each case, using $\|v\|_2^2 \le u^\top C_a u$ (as $0 \preceq C_a \preceq I$):

\medskip

\begin{itemize}
\item \emph{Branch $j=1$:} Normalize $z = v_A$ to $\|z\|_2 = 1$ in \cref{lem:phase-one-direction}. Since $a_i \in [\delta, 1 - \delta]$ on $A$, we have
\[
 u^\top C_a u \le \delta^{-1} + 12, \qquad
 P_1(v) - u^\top C_a u \ge 12\sum_{i\in A}\frac{a_i}{1 - a_i}z_i^2 \ge 12\delta.
\]
To bound $\|u\|_2$, set $C_A=(C_a)_{AA}$ and
$H=\operatorname{diag}(1/a_A)+12I$. The construction in the proof
of ~\cref{lem:rank-d-phase-one}, applied to $C_A$ as in \cref{lem:phase-one-direction}, gives
$u_A^\top C_Au_A>u_A^\top H^{-1}u_A$.
Since $a_i\ge\delta$ on $A$, we have
$
H^{-1}\succeq \frac{\delta}{1+12\delta}I$.
Moreover, $z=C_Au_A$ and $\|z\|_2=1$, so
\[
\frac{\delta}{1+12\delta}\|u\|_2^2
<u_A^\top C_Au_A
=u_A^\top z
\le\|u\|_2.
\]
The parameters ensure $\delta\le1/12$, and hence
$\|u\|_2\le2/\delta$. Therefore
$
\|v\|_2^2+\|u\|_2^2
\le\delta^{-1}+12+4\delta^{-2}
\le5\delta^{-2}.
$
Rescaling $(v, u)$ to unit norm gives $P_1(v) - u^\top C_a u \ge (12/5)\delta^3 \ge 1/R$.

\medskip

\item \emph{Branch $j=2$:} Normalize $\sum_{i\in A} z_i^2/[a_i(1 - a_i)] = 1$ in \cref{lem:phase-two-direction}, so that $u^\top C_a u \le 2$ and $P_2(v) - u^\top C_a u \ge 1$. The max-cut construction in \cref{lem:rank-d-laplacian} writes $z' = L\widetilde u$ with $\widetilde u^\top\diag(L)\widetilde u \le 4$. Since $L_{ii} = a_i(1 - a_i) \ge 3\delta/4$ for $i \in A$, we have $\|\widetilde u_A\|_2^2 \le 16/(3\delta)$. If the auxiliary vertex $*$ is present, $(L\widetilde u)_* = z'_* = 0$ implies that $\widetilde u_*$ is a weighted average of $\{\widetilde u_i : i \in A\}$; subtracting $\widetilde u_* \one$ sets the $*$-coordinate to zero without changing $L\widetilde u$ or $u^\top C_a u$, yielding
\[
 \|u\|_2^2 \le 2(n+1)\|\widetilde u_A\|_2^2 \le 22n/\delta, \qquad
 \|v\|_2^2 + \|u\|_2^2 \le 24n/\delta.
\]
Rescaling $(v, u)$ to unit norm gives $P_2(v) - u^\top C_a u \ge \delta/(24n) \ge \delta^3 = 1/R$ by \eqref{cur:parameters} \qedhere.
\end{itemize}
\end{proof}

\begin{lemma}[Computable direction]\label{cur:direction}
For an available branch $j$ and $\gamma \in (0, 1)$, a procedure returns a rational pair $(v, u)$ or reports failure in time $\operatorname{poly}(n, b, 1/\delta, 1/\sigma, \log(1/\gamma))$ and the state encoding length. Every returned pair satisfies \eqref{cur:direction-space} and $\|v\|_2^2 + \|u\|_2^2 \le 1$, and with probability at least $1 - \gamma$ (deterministically with a value oracle), it succeeds and satisfies \eqref{cur:certificate}.
\end{lemma}
\begin{proof}
Set $\kappa = (100RnK/\sigma)^4$ in \eqref{cur:penalty}, and invoke Lemma~\ref{cur:oracle} to obtain an estimate $\widehat C \succeq 0$ satisfying $\|\widehat C - C_a\|_{\rm op} \le 1/\kappa$ with probability at least $1 - \gamma$.

We search for $(v, u)$ in the exact rational subspace $\mathcal{V} = \{(v, u) : v \in T_F,\ v(A_\ell) = 0\ (\forall \ell),\ u_{[n]\setminus A} = 0\}$ defined by \eqref{cur:direction-space}, using the quadratic form $\mathcal{Q}_j(v, u) = P_j(v) - u^\top\widehat C u - \kappa\|v - \widehat C u\|_2^2$ from \eqref{cur:penalty}. When $\|\widehat C - C_a\|_{\rm op} \le 1/\kappa$, the exact unit-norm pair $(v^*, u^*) \in \mathcal{V}$ from Lemma~\ref{cur:witness} ($v^* = C_a u^*$) satisfies $\|v^* - \widehat C u^*\|_2 \le 1/\kappa$, and hence
\[
 \mathcal{Q}_j(v^*, u^*) \ge \bigl(P_j(v^*) - u^{*\top} C_a u^*\bigr) - \|C_a - \widehat C\|_{\rm op} - \kappa\|v^* - \widehat C u^*\|_2^2 \ge 1/R - 2/\kappa > 1/2R.
\]
Thus the shifted quadratic form $\widetilde{\mathcal{Q}}_j(v, u) := \mathcal{Q}_j(v, u) - (\|v\|_2^2 + \|u\|_2^2)/(4R)$ is strictly positive at $(v^*, u^*) \in \mathcal{V}$. Using Gaussian elimination to find a rational basis for $\mathcal{V}$ and exact symmetric $LDL^\top$ block diagonalization (with $1 \times 1$ and $2 \times 2$ pivots) on the restricted quadratic form $\widetilde{\mathcal{Q}}_j$, we extract a rational vector $(v, u) \in \mathcal{V}$ with $\widetilde{\mathcal{Q}}_j(v, u) > 0$. Rescaling $(v, u)$ by a power of $2$ so that $\|v\|_2^2 + \|u\|_2^2 \in [1/4, 1]$ gives
\[
 \mathcal{Q}_j(v, u) \ge \frac{1}{4R}\bigl(\|v\|_2^2 + \|u\|_2^2\bigr) \ge \frac{1}{16R}.
\]
Since $P_j(v) \le 13/\delta \le R$ and $\widehat C \succeq 0$, having $\mathcal{Q}_j(v, u) > 0$ forces $\kappa\|v - \widehat C u\|_2^2 \le P_j(v) \le R$, so $\|v - \widehat C u\|_2 \le \sqrt{R/\kappa}$. Together with $\|\widehat C - C_a\|_{\rm op} \le 1/\kappa$, this implies \eqref{cur:certificate}:
\[
 \|v - C_a u\|_2 \le \sqrt{R/\kappa} + 1/\kappa \le \left(\sigma/4Kn\right)^2, \qquad
 P_j(v) - u^\top C_a u \ge \mathcal{Q}_j(v, u) - 1/\kappa \ge 1/32R.
\qedhere \]
\end{proof}

\paragraph{Failure probability and bit complexity.}\label{cur:b:accounting}
Let $T = \operatorname{poly}(n, b, 1/\epsilon)$ be the upper bound on the number of iterations from the proof of Theorem~\ref{prop:finite-moves}. Each iteration makes at most four calls to Lemmas~\ref{cur:oracle} and~\ref{cur:direction}; allocating failure probability $\rho/(4T)$ to each call yields total failure probability at most $\rho$ by a union bound. Moreover, the Carath\'eodory rounding step in Section~\ref{cur:reset} resets the denominator of $(a, x)$ at each iteration, ensuring polynomial bit complexity throughout.

\subsection{Solving the convex relaxation}\label{app:solving-frac}\label{cur:b:initialization}
\begin{proposition}[Solving the relaxation]\label{cur:b:optimization}
Suppose $\mathcal{R} \neq \varnothing$. For any rational $\epsilon, \rho \in (0, 1)$, we can compute a rational $(a^0, x^0) \in \mathcal{R}$ satisfying $f(a^0, x^0) \ge \mathrm{REL} - \epsilon$ in time $\mathrm{poly}(n, b, 1/\epsilon, \log(1/\rho))$, deterministically with a value oracle and with probability at least $1 - \rho$ with a coefficient oracle.
\end{proposition}

\begin{proof}
Since $f$ is concave on $\mathcal{R}$ and $\mathcal{R}$ has an exact polynomial-time separation oracle (Appendix~\ref{cur:c:section}), we can maximize $f$ using the ellipsoid method with approximate supergradients \cite[Appendix~E.2, Theorem~18]{SV19}. Two technical issues arise: $\mathcal{R}$ may not be full-dimensional (and $\nabla f$ blows up as $a_i, x_i \to 0$), and $f, \nabla f$ can only be approximated via dual weight fitting (Lemma~\ref{cur:oracle}).
We now describe how to handle these.

\medskip
\noindent {\em Interior restriction.}
Using linear optimization over the integral vertices of $\mathcal{R}$ (Lemma~\ref{cur:b:pair-optimization}), we greedily find $s \le 2n+1$ affinely independent vertices $v_1, \dots, v_s \in \{0,1\}^{2n}$ spanning $\mathrm{aff}(\mathcal{R})$. Their average $y_* = (a^*, x^*) := \frac{1}{s}\sum_{j=1}^s v_j \in \mathrm{relint}(\mathcal{R})$ satisfies every non-tight integer inequality of $\mathcal{R}$ with slack at least $1/(2n+1)$ (coordinates with $a^*_i = 0$ vanish on all of $\mathcal{R}$ and are deleted from $p$).

Restricting to $\mathcal{R}_\alpha := (1 - \alpha)\mathcal{R} + \alpha y_*$ inside $\mathrm{aff}(\mathcal{R})$, where $\alpha := \epsilon^2 / (100 n K^2)$ and $K = \mathrm{poly}(n,b)$ is the H\"older constant from Lemma~\ref{cur:continuity}, ensures inner radius at least $\alpha/\mathrm{poly}(n)$, coordinate lower bounds $x_i \ge a_i \ge \alpha/(2n+1)$, and $\max_{\mathcal{R}_\alpha} f \ge \mathrm{REL} - K\sqrt{2n\alpha} \ge \mathrm{REL} - \epsilon/3$.

\medskip
\noindent {\em Approximate subgradients.}
To find an approximate subgradient of $f$ at a query point $(a, x) \in \mathcal{R}_\alpha$, we construct an explicit concave function $\bar{f}$ that upper bounds $f$ everywhere on $\mathcal{R}_\alpha$ and is within $\epsilon/6$ of $f$ at $(a, x)$. Recall that for any $(a', x') \in \mathcal{R}_\alpha$,
\[
f(a', x') = \Bigl(E_p(a') + \sum_{i=1}^n a'_i \log a'_i\Bigr) + \sum_{i=1}^n a'_i \log \frac{x'_i}{a'_i}
= \inf_{y > 0}\Bigl\{\log p(a' \circ y) - \sum_{i=1}^n a'_i \log y_i\Bigr\} + \sum_{i=1}^n a'_i \log \frac{x'_i}{a'_i}.
\]
At the query point $(a, x)$, we invoke Lemma~\ref{lem:eval-fixed-z} with accuracy $\eta = \epsilon/6$ to find weights $z > 0$ such that $\log p(z) - \sum_i a_i \log z_i \le E_p(a) + \epsilon/6$. Setting $y_i = \tilde{z}_i := z_i / a_i$ in the infimum above (instead of optimizing over $y$) gives an upper bound $\bar{f}(a', x')$ on $f(a', x')$ that holds for all $(a', x') \in \mathcal{R}_\alpha$:
\begin{equation}\label{cur:b:majorant}
f(a', x') \le \bar{f}(a', x') := \log p(a' \circ \tilde{z}) - \sum_{i=1}^n a'_i \log \tilde{z}_i + \sum_{i=1}^n a'_i \log \frac{x'_i}{a'_i}.
\end{equation}
As $\bar{f}(a', x')$ is jointly concave in $(a', x')$ (as $a' \mapsto \log p(a' \circ \tilde{z})$ and $(a'_i, x'_i) \mapsto a'_i \log(x'_i/a'_i)$ are concave), and at $(a, x)$ (where $a \circ \tilde{z} = z$) it satisfies
$f(a, x) \le \bar{f}(a, x) \le f(a, x) + \epsilon/6$.
Differentiating~\eqref{cur:b:majorant} at $(a, x)$ gives the exact gradient $g = \nabla \bar{f}(a, x)$:
\[
\frac{\partial \bar{f}}{\partial a_i}(a, x) = \frac{\mu_z(i)}{a_i} - \log \tilde{z}_i + \log \frac{x_i}{a_i} - 1, \qquad
\frac{\partial \bar{f}}{\partial x_i}(a, x) = \frac{a_i}{x_i},
\]
where $\mu_z(i) = \Pr_{I \sim \mu_z}[i \in I] = z_i \partial_i p(z)/p(z)$.

Since $x_i \ge a_i \ge \alpha/(2n+1)$ on $\mathcal{R}_\alpha$, we can approximate $\mu_z(i)$ and the logarithms via Lemma~\ref{cur:oracle} to obtain an approximate gradient $\hat{g}$ with $\|\hat{g} - g\|_\infty \le \epsilon/(12n)$. By concavity of $\bar{f}$ and $\|(a'-a, x'-x)\|_1 \le 2n$, every $(a', x') \in \mathcal{R}_\alpha$ satisfies
\[
f(a', x') \le \bar{f}(a', x') \le \bar{f}(a, x) + \langle g, (a' - a, x' - x) \rangle \le f(a, x) + \langle \hat{g}, (a' - a, x' - x) \rangle + \epsilon/3.
\]
Thus $\hat{g}$ is a valid $\epsilon/3$-approximate subgradient of $f$ at $(a, x)$.
\end{proof}

\section{Matroid Preliminaries}\label{cur:c:section}\label{cur:b:decomposition}

In this section, we show how the polyhedral primitives required in Section~\ref{sec:finite}
can be implemented deterministically in polynomial time using independence oracles for $\N, \M$ and  via submodular minimization and matroid intersection.
Let $\M = ([n], \mathcal{I})$ be a matroid with  rank function $r_{\M}:2^{[n]}\rightarrow \mathbb{Z}_+$. Recall the base polytope is given by
\[
P(\M) = \bigl\{ z \in \R_{\ge 0}^n : z([n]) = r_{\M}([n]),\;\; z(S) \le r_{\M}(S) \text{ for all } S \subseteq [n] \bigr\}.
\]

\begin{lemma}\cite{GLS93,Sch03}\label{lem:matroid_prelim}
Given an independence oracle for a matroid $\M = ([n], \mathcal{I})$, we can compute in deterministic polynomial time:
\begin{enumerate}
    \item $r_{\M}(S)$ of any $S \subseteq [n]$,
    \item separate $z \in \R^n$ from $P(\M)$
    \item For $z \in P(\M)$ with minimal face $Q$, compute the linear equations describing tangent space $T_Q$.
    \item Given $x\in P(\M)$, $v\in\mathbb{R}^n$, and
rational $\ell\le 0\le u$, compute the exact endpoints of
\[
\{t\in[\ell,u]:x+tv\in P(\M)\}.
\]
\end{enumerate}
\end{lemma}

In a directional step with $y = (a, x)$ and $\Delta = (v, w)$ from \eqref{eq:proportional-move}, or during the proportional extension, we must find the extreme step sizes $t$ in an interval (such as $[-h, h]$ or $[0, 1]$) keeping $y + t\Delta \in \cR$.  This can be implemented using property (4) above.

\subsection{Integral pairs and convex decompositions}\label{cur:c:pairs}
\begin{lemma}
\label{cur:b:two-copy}\label{cur:b:pair-optimization}
The feasible region satisfies
$\cR = \conv\{ (\one_I, \one_B) : I \in \cB(\N),\ B \in \cB(\M),\ I \subseteq B \}$.
Moreover, linear optimization over $\cR$ (and detecting $\cR = \varnothing$) has polynomial oracle and bit complexity via weighted matroid intersection.
\end{lemma}
\begin{proof}
Under the invertible map $(a, x) \mapsto (a, b) := (a, x - a)$, we have $(a, x) \in \cR$ if and only if:
\begin{enumerate}
    \item[(i)] $a \in P(\N)$, $0 \le b \le 1$, and $b([n]) = r - d$; and
    \item[(ii)] $a, b \ge 0$ and $a + b \in P(\M)$.
\end{enumerate}
For an integral vector $(a, b) = (\one_I, \one_J) \in \{0,1\}^{2n}$, (i) holds iff $I \in \cB(\N)$ and $|J| = r - d$, while (ii) holds iff $I \cap J = \varnothing$ and $B := I \cup J \in \cB(\M)$ (so $x = a + b = \one_B$ with $I \subseteq B$).

On two disjoint copies of $[n]$, condition~(i) is $(a, b) \in P(\mathcal{N}_1)$, where $\mathcal{N}_1$ is the direct sum of $\N$ on the first copy and the rank-$(r-d)$ uniform matroid on the second; condition~(ii) is $(a, b) \in P(\mathcal{N}_2)$, where $\mathcal{N}_2$ is the parallel extension of $\M$ ($(I, J)$ is independent iff $I \cap J = \varnothing$ and $I \cup J \in \mathcal{I}(\M)$). Both matroids have rank $r$ and inherit independence oracles from $\N, \M$. Thus $(a, x) \mapsto (a, x - a)$ identifies $\cR$ with $P(\mathcal{N}_1) \cap P(\mathcal{N}_2)$, which is integral with vertices corresponding to $(\one_I, \one_B)$ with $I \subseteq B$ \cite[Corollary~41.12d]{Sch03}. For objective $c \cdot \one_I + e \cdot \one_B = (c + e) \cdot \one_I + e \cdot \one_J$, assigning the two copies weights $c_i + e_i$ and $e_i$ reduces optimization and emptiness detection to weighted matroid intersection \cite[Theorems~41.4 and~41.8]{Sch03}.
\end{proof}

\begin{proposition}[Decomposition]\label{cur:c:decomposition}
\label{cur:b:decomposition-result}\label{cur:b:column-recovery}
Given rational $y = (a, x) \in \cR$, one can compute in polynomial time a convex decomposition $(a, x) = \sum_{j=1}^s \lambda_j (\one_{I_j}, \one_{B_j})$ into $s \le 2n+1$ integral feasible pairs with positive rational weights $\lambda_j > 0$. Every returned vertex lies in every face of $\cR$ containing $y$.
\end{proposition}
\begin{proof}
Applying algorithmic matroid-intersection decomposition \cite[Theorem~41.13]{Sch03} to $(a, x - a) \in P(\mathcal{N}_1) \cap P(\mathcal{N}_2)$ on the $2n$-element ground set gives a convex combination of $s \le 2n+1$ common independent sets $(\one_{I_j}, \one_{J_j})$ with $\lambda_j > 0$. Since $|I_j| + |J_j| \le k$ and their weighted average has size $a([n]) + b([n]) = k$, each positively weighted $(I_j, J_j)$ is a common basis, mapping back via $B_j = I_j \cup J_j$ to $(\one_{I_j}, \one_{B_j})$. Finally, for any valid inequality of $\cR$ tight at $y$, the nonnegative vertex slacks have weighted average zero, so every returned vertex has zero slack and lies in every face containing $y$.
\end{proof}

\end{document}